# Picosecond photoelastic response to terahertz coherent phonons in kagome semimetal $Mn_3Sn$

Anton K. Samusev[1*], Andrey V. Akimov[1,2], Anneke Reinold[1], Tomohiro Uchimura[3,4], Siyu Duan[1], Tim Modrow[1], Leonid E. Golub[5], Dirk Schemionek[1], Steven Nicolai[1], Jörg Debus[1,6], Manfred Bayer[1], Shunsuke Fukami[3], Zhe Wang[1], Alexey V. Scherbakov[1,6]

*[1]Department of Physics, TU Dortmund University, Otto-Hahn-Str. 4a, 44227 Dortmund, Germany*
*[2]School of Physics and Astronomy, University of Nottingham, University Park NG7 2RD, United Kingdom*
*[3]Research Institute of Electrical Communication, Tohoku University, Sendai, Japan*
*[4]Graduate School of Engineering, Tohoku University, Sendai, Japan*
*[5]Institute of Theoretical Physics and Halle-Berlin-Regensburg Cluster of Excellence CCE, University of Regensburg, 93040 Regensburg, Germany*
*[6]Dortmund Center for Advanced Exploration of Dynamics Across Limits Using Spectroscopy (DAEDALUS), TU Dortmund University, Otto-Hahn-Str. 4a, 44227 Dortmund, Germany*

*[*]Corresponding author: anton.samusev@tu-dortmund.de*

## Abstract

Ultrafast approaches for manipulating magnonic and spintronic responses enable the control of spin dynamics on intrinsic timescales, opening routes to information processing beyond limits of conventional electronics. Kagome semimetals with topologically nontrivial band structures and unconventional antiferromagnetic phases provide a promising platform for modulating spin-related properties in the terahertz (THz) range. Here, picosecond-steep acoustic pulses are injected into 20- and 30-nm-thick $Mn_3Sn$ kagome semimetal layers by photoexcitation of an acoustic transducer, and the ultrafast photoelastic response is monitored via polarization-resolved measurements of reflected probe light. The experiments employ a “remote” THz acoustic excitation geometry, in which the acoustic transducer is separated from $Mn_3Sn$ layer by thick crystalline MgO substrate, minimizing thermal and optical side effects. Remarkably, the polarization-rotation signal exhibits sharp picosecond-scale features with a characteristic rise time of ~2 ps, whereas considerably slower ellipticity modulation follows a typical photoelastic temporal response for layers thicker than 10 nm. Transfer-matrix calculations show that these picosecond-scale features originate from the interplay between real and imaginary parts of the dielectric and photoelastic parameters of $Mn_3Sn$. These results demonstrate ultrafast photoelastic dynamics in THz-acoustically driven kagome semimetals and provide a basis for future studies of acoustic control of their electronic and magnetic properties.

# Introduction

Kagome metals have emerged as a versatile platform for exploring and controlling correlated topological matter. A rich set of physical properties has been found in kagome metals, including non-collinear magnetism [1], Weyl fermions [2,3], large anomalous spin transport effects [4], and the interplay between topology and electronic correlations [5]. The couplings between the electronic, magnetic, and structural degrees of freedom lead to a highly sensitive response of kagome metals to small external perturbations. This provides a promising route toward controlling THz magnons and spin transport that are central in emerging antiferromagnetic spintronics [6,7]. In this context, antiferromagnetic kagome metals are of particular interest for the investigation of THz spin dynamics [8], which, however, remains scarce.

Strain is one of the most effective means for manipulating magnetic order in antiferromagnetic kagome metals [9,10]. This motivates the use of THz acoustic techniques to drive and probe ultrafast dynamics in these materials. Currently, accumulated fundamental knowledge indicates that THz acoustic wavepackets that carry strain as large as 1% [11] can effectively control the electronic [12-15], optical [16-20], structural [21], and plasmonic [22] properties in solids and nanostructures. The recent experimental demonstration of the generation and detection of coherent acoustic wavepackets with frequencies up to ~3 THz and sub-nanometer wavelengths [23] opens the way to practical applications of THz acoustics in information and communications technologies. THz acoustics also offers a promising route toward high-frequency magnonics and ultrafast spintronics reaching the level of spin manipulations realized in ferromagnets with much lower-frequency GHz phonons [24-36]. The role of acoustic THz phonons has been recently highlighted in the experiments on coherent magnon generation in antiferromagnetic insulators [37]. Despite the fact that efficient THz spin-phonon interaction in ferromagnets takes place, the aim nowadays is to find the optimal material where such interaction could be exploited in functional spin devices. n the present work, we show that kagome metals are promising candidates for such studies due to the combination of their acoustic, electronic, and magnetic properties.

The generation and detection of coherent THz acoustic phonons use exclusively optical techniques that convert light into dynamical strain for generation, or vice versa – dynamical strain to light modulation for detection [38-40]. The transformation of dynamical strain into an optical signal is described exclusively by the photoelastic effect, which may incorporate various microscopic mechanisms related to the optical, electronic, and magnetic properties of the material [38–40]. In this respect, comprehensive studies of THz photoelasticity in kagome semimetals provide a basis for further exploitation in ultrafast applications, including ultrafast spintronics.

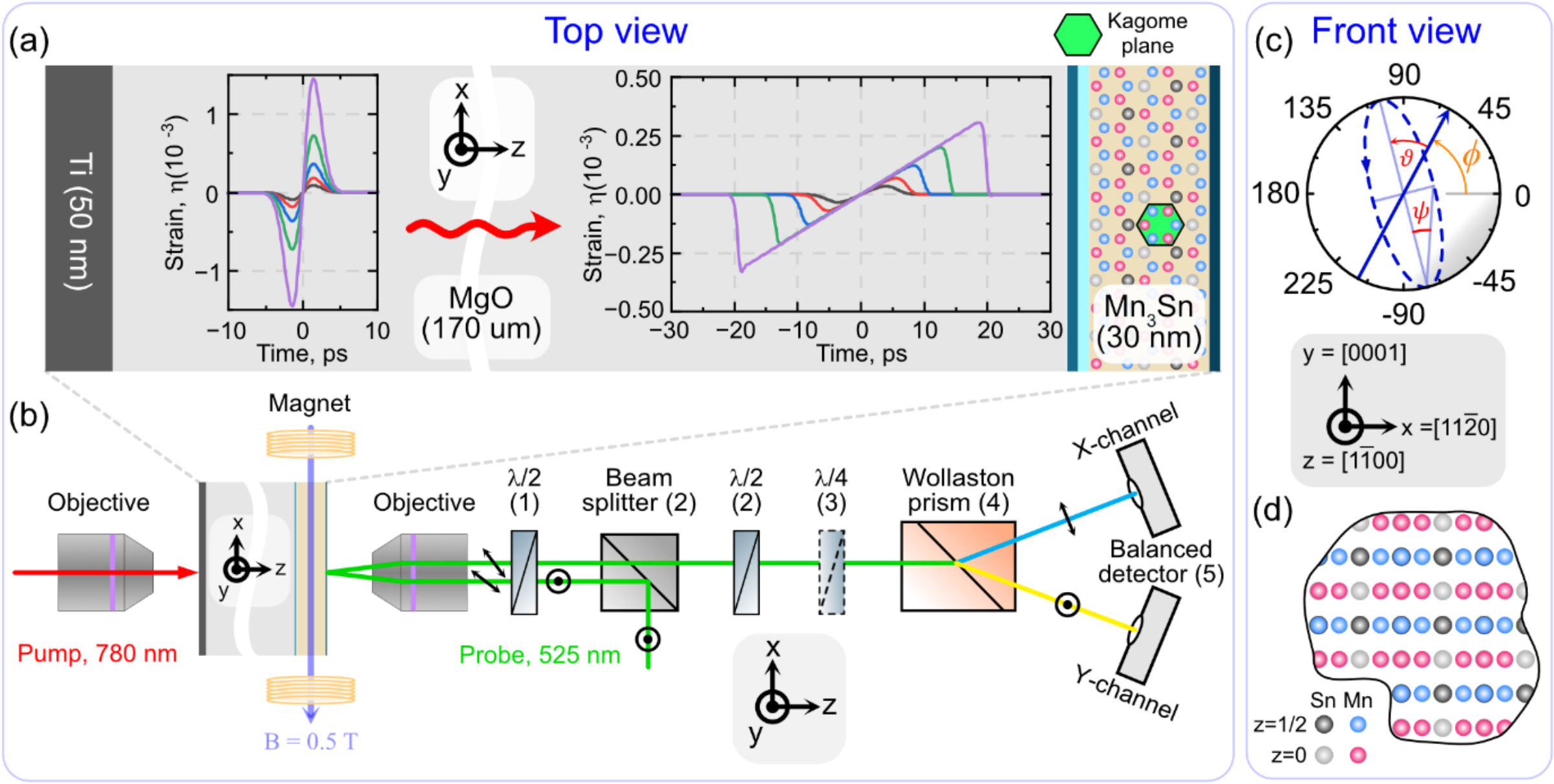

**Figure 1. Sample and experimental setup.** (a) The 30-nm-thick $(1\bar{1}00)$ $Mn_3Sn$ layer is grown on top of a monocrystalline $(110)$ MgO substrate. A 50-nm titanium layer at the back side of the MgO substrate serves as an opto-acoustic transducer, generating a high-amplitude bipolar strain pulse. The simulated strain pulse shapes before and after propagation through the MgO substrate are shown in the left and right panels, respectively. (b) In the experiment, the Ti transducer at the back side of the sample is excited by 100-fs pump pulses. The acoustically induced polarization rotation and ellipticity modulation of the linearly polarized probe pulse reflected from the $Mn_3Sn$ layer are measured using a differential scheme. For the description of optical elements, see the Methods Section. (c) The orientation of the polarization plane of the incident probe pulse and acquired acoustically induced polarization rotation and ellipticity are defined by the angles $\phi$, $\vartheta$ and $\psi$, respectively. (d) Atomic front-view projection of the $Mn_3Sn$ crystal lattice in the xy plane, revealing crystal anisotropy.

In this work, we describe a THz acoustic experiment performed on the kagome semimetal $Mn_3Sn$, which is known primarily for its unusual magnetic and electronic properties typical for this class of materials [42-44]. We excite the $Mn_3Sn$ with a THz acoustic pulse and monitor the photoelastic response by measuring the polarization of the reflected optical probe beam. We reveal the picosecond peaks in the measured photoelastic response, which we explain by the optical and photoelastic properties of the sample under study, and suggest several possible microscopic mechanisms involving the electronic and magnetic properties of the material. Despite the fact that we do not highlight the exact microscopic mechanism, the experimental results and the analysis provide the basis for measuring and modelling the ultrafast photoelastic response induced by THz coherent acoustic phonons and pave a path for further exploring kagome semimetals, concentrating on their specific electronic or magnetic properties.

# Results and discussion

## *Experiment*

The major part of the experiments are carried out at low temperature $T = 5\ K$. The studied samples represent 30-nm- and 20-nm-thick $Mn_{3.05}Sn_{0.95}$ layers, grown in the $[1\bar{1}00]$ direction on top of [110] MgO substrate, see Figure 1a, using a method described in the Methods Section and in Ref. [45]. The $xy$ plane with the two inequivalent crystallographic axes $x = [11\bar{2}0]$ and $y = [0001]$ corresponds to the sample surface (front view in Figure 1). The $Mn_{3 \cdot 05}Sn_{0 \cdot 95}$ films investigated in the present study exhibit a low-temperature incommensurate magnetic state at T = 5 K. This assignment is supported by earlier systematic measurements of temperature-dependent magnetization and the anomalous Hall effect in epitaxial $Mn_{3+x}Sn_{1-x}$ films of this kind with different compositions, reported in Ref. [58]. These measurements established a transition into an incommensurate magnetic state at low temperatures for compositions below approximately x = 0.12, including the composition in the samples investigated in the present work.

The experimental scheme and the setup are shown in Figures 1a and 1b, respectively. We use the “remote” THz acoustic scheme [18,24], in which the generation and detection of acoustic phonons are separated in space, in our case, by a MgO substrate with a thickness of 170 µm. The 50-nm-thick Ti film deposited on the substrate side opposite the $Mn_3Sn$ layer serves as an opto-acoustic transducer. It is excited by 100-fs pump pulses with a central wavelength of 780 nm and a maximum fluence of 20 $mJ/cm^2$. As a result, the bipolar strain pulse (see Figure 1a) with a duration of ~5 ps and maximum amplitude ~$10^{-3}$ is injected into the MgO substrate [40]. While propagating through the substrate, the strain pulse is transformed according to the nonlinear, dispersive, and dissipative properties of MgO [46], and finally, at sufficient pump fluence, the dynamical strain $\eta(z, t)$ in the acoustic wavepacket possesses an *N*-shape in the vicinity of the interface with the $Mn_3Sn$ layer, as shown in Figure 1a. The durations of the leading and trailing edges decrease to ~1 ps and coherent phonon wave packet reaches the THz frequency range. The temporal separation between leading and trailing edges reaches 40 ps at the maximum fluence. The remote scheme avoids strong side effects of the direct optical excitation, such as lattice and electron heating and optically induced phase transitions. Performing the experiment at $T$ = 5= K enables delivery of a THz acoustic excitation from the Ti transducer to the $Mn_3Sn$ layer via the MgO substrate, with minimal attenuation and scattering.

The effect of THz acoustic pulse in the $Mn_3Sn$ layer is detected using an optical probe pulse with a central wavelength of 525 nm, generated by another laser incorporated with the pump laser via the Asynchronous Optical Sampling (ASOPS) system, described in detail elsewhere [47]. In our experiments, we measure the changes in the probe light’s polarization, which allows us to obtain important information about complex phase-related photoelastic effects. Moreover, in anisotropic materials, it improves the signal-to-noise ratio as compared to traditional measurements of reflected or transmitted light intensity modulation. In the experiment (see Figure 1b), the linearly polarized probe beam is aligned into the collection channel and routed toward the sample. After the reflection, the beam acquires both static (anisotropy-induced) and dynamic (THz acoustic pulse-induced) polarization rotation $\vartheta(t)$, and ellipticity $\psi(t)$ as defined in Figure 1c. The optical scheme is described in detail in the Methods section.

Figure 2 shows $\vartheta(t)$ and $\psi(t)$ signals measured when the dynamical strain $\eta(z,t)$ is injected into the $Mn_3Sn$ layer. Understanding the complex temporal shape of these signals is the central aim of this work. Figure 2a, which shows pump-fluence-dependent polarization-rotation signals, confirms the importance of nonlinear acoustic properties in the propagation of the THz acoustic pulse through the MgO substrate. The larger the pump fluence, the earlier the polarization rotation signal $\vartheta(t)$ starts. Such behavior is well known and explained by the nonlinear elastic properties in the MgO substrate [46]. For the highest pump fluence $J \sim 20$ mJ/cm$^2$ on the Ti transducer, the temporal shape of $\vartheta(t)$ can be resolved into two well-distinguished temporal groups labeled *lead* and *trail* in Figure 2a. The time gap between these groups is around 40 ps, which is equal to the time between the leading and trailing edges of the N-shaped strain pulse $\eta_N(z,t)$, injected into the $Mn_3Sn$ layers (see the scheme in Figure 1a). The measured signals presented in all other panels across all figures in this work are obtained at the highest pump fluence.

For comparison, we also measured the transient reflectivity under identical experimental conditions. Unlike the polarization-rotation response, the reflectivity signal does not exhibit pronounced picosecond-scale features. The polarization-rotation and ellipticity measurements, both performed using balanced detection, also exhibit substantially lower noise levels and higher signal-to-noise ratios (see Supporting Information, Section S6). For these reasons, we focus our study on time-resolved measurements of the polarization state.

The examples of $\vartheta(t)$ and $\psi(t)$ signals measured in different experimental conditions are presented in Figures 2b, 2c, and 2d. In particular, Figure 2b shows $\vartheta(t)$ and $\psi(t)$ signals on the same panel for better comparison of the temporal shapes, without revealing a systematic dependence on the external magnetic field. Additional measurements at different magnetic fields and sample positions reveal variations of comparable magnitude (see Supporting Information, Figure S10). Therefore, no systematic field-odd contribution can be reliably resolved within the experimental reproducibility.

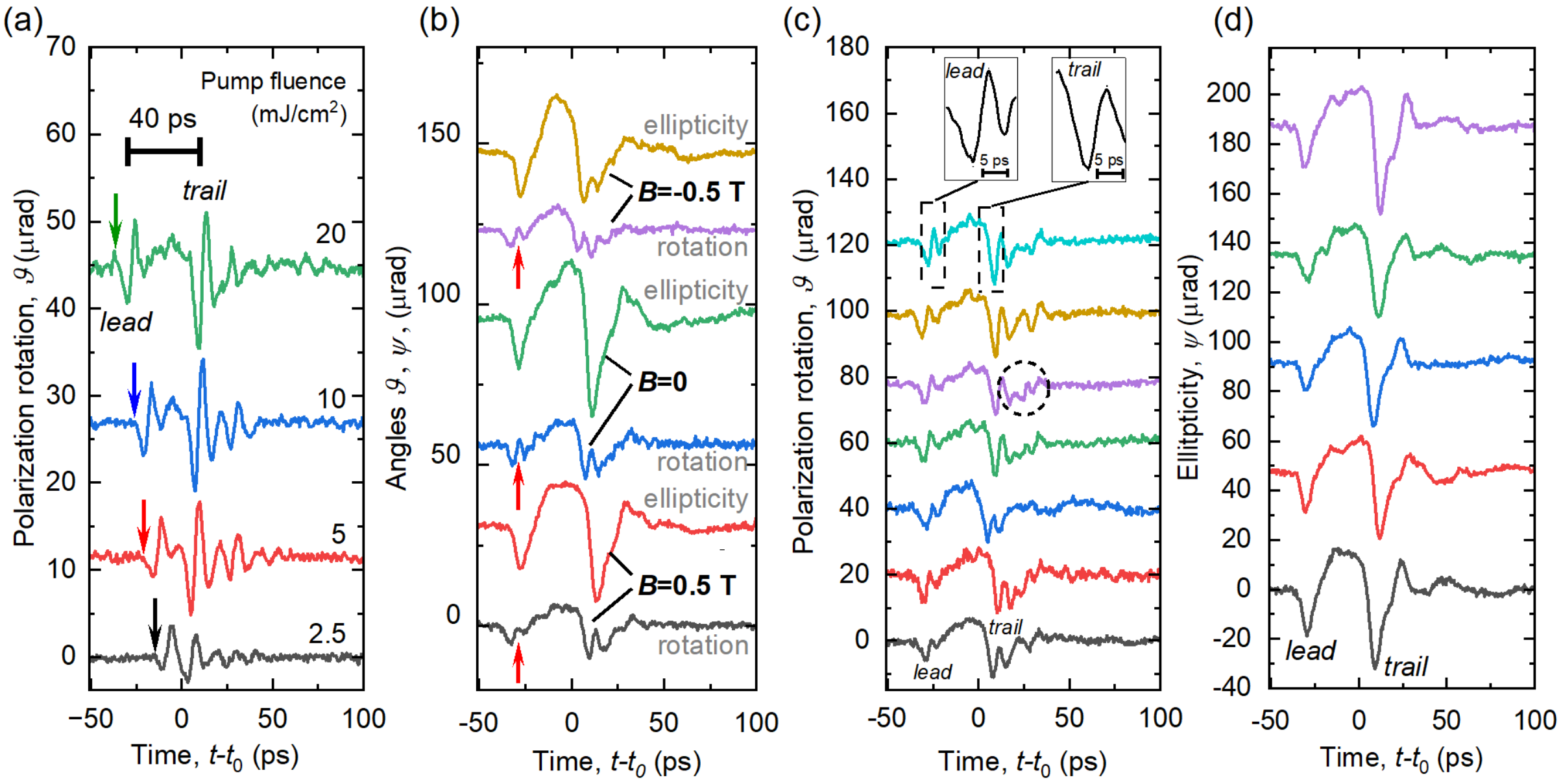

**Figure 2. Polarization rotation $\boldsymbol{\vartheta(t)}$ and ellipticity $\boldsymbol{\psi(t)}$ induced by a THz acoustic pulse.** (a) Polarization rotation signals $\vartheta(t)$ for various pump fluences on the Ti transducer. The arrows indicate the arrival time of the acoustic pulse leading edge to the $Mn_3Sn$/MgO interface. (b) The signals measured when the magnetic field $\boldsymbol{B}$ is applied along $(1\bar{1}00)$ direction. The arrows indicate picosecond-scale features in $\vartheta(t)$. (c, d) Polarization rotation (c) and ellipticity (d) signals measured at different regions of the $Mn_3Sn$ layer, respectively; the insets in (c) show the zoomed fragments for polarization rotation signals. The circle denotes oscillations in the trailing part of the polarization rotation signal that are dependent on the specific measurement point. In all panels, the time axis is shifted relative to the pump excitation on the time $t_0$, which corresponds to the propagation time of the acoustic pulse from the transducer to the opposite surface of the sample with the $Mn_3Sn$ layer.

The measured polarization rotation signals $\vartheta(t)$ show picosecond-scale temporal peaks with a duration less than 5 ps. The zoomed fragments of these peaks are presented in the insets of Figure 2c. Ellipticity signals $\psi(t)$ are much smoother (see Figure 2d). They also consist of leading and trailing temporal groups, but none of the measured ellipticity signals possess sharp temporal peaks in the lead interval as polarization rotation does. The signals presented in Figures 2c and 2d confirm that such features are reproducible across various points of the $Mn_3Sn$ layer. The common feature of all measured signals is the presence of picosecond-scale temporal peaks in $\vartheta(t)$. Such peaks are not typical for conventional photoelastic response, which usually shows two temporal peaks with durations close to the acoustic propagation time $t_d = d/s$ ($d$ is the thickness of the layer and $s$ is the velocity of the longitudinal sound in $Mn_3Sn$) across the layer for the incident *N*-shape acoustic pulse [48]. The signals with a shape close to the expected conventional photoelastic response are observed for all measured ellipticity signals $\psi(t)$. These signals do not show picosecond peaks and consist of temporarily broad features. Additional measurements reveal that the picosecond-scale features in the polarization-rotation response persist at temperatures up to 150 K, with only minor changes in the overall temporal profiles (see Supporting Information, Section S5 for details).

We additionally investigated the dependence of the photoelastic response on probe fluence. Measurements performed over the range of 0.07–1.2 $mJ/cm^2$ reveal essentially unchanged temporal profiles despite substantial variations in the signal-to-noise ratio (see Supporting Information, Section S7). This confirms that the observed picosecond-scale dynamics are not significantly affected by probe-induced perturbations under our experimental conditions.

Some specific features of the temporal shape in the trailing part of $\vartheta(t)$ and $\psi(t)$ are sensitive to the measurement point. There are signals showing a few oscillations with a period of ~10 ps marked in Figure 2c by a dashed circle. These oscillations cannot be explained by elastic vibrations of the $Mn_3Sn$ layer, taking into account additional thin nanometre layers of Ta and W (see Supporting Information, Section 2). We do not exclude that these oscillations could indicate magnetic ordering [49] in certain microareas of the $Mn_3Sn$ layer. Currently, we leave this result for more detailed studies in the near future.

Figures 3a and 3b show the dependencies of $\vartheta(t)$ and $\psi(t)$ signals on the angle $\phi$ (see the scheme in Figure 1c) of linear polarization of the incident probe light. The main features of the temporal shapes, and particularly the existence of sharp temporal picosecond peaks in $\vartheta(t)$, are independent of $\phi$. Meanwhile, there is a strong polarization dependence of the amplitudes and signs of both $\vartheta(t)$ and $\psi(t)$. Their response to the THz acoustic pulse vanishes when the probe polarization is parallel to either $x$ or $y$ crystallographic axes, i.e., $\phi = 0^\circ$, 90°, 180°, or 270°. The polarity of the signal amplitudes (see Fig. 3a,c) in both the leading and trailing temporal intervals changes when $\phi$ passes each of these angles. From this behavior, we can readily infer the absence of strong Faraday rotation – the first-order magneto-optical effect described by the antisymmetric part of the off-diagonal components of the permittivity tensor. The absence of a systematic dependence of the signals $\vartheta(t)$ and $\psi(t)$ on the external magnetic field $B$ (see Figure 2b) is consistent with this conclusion. However, small field-odd magneto-optical contributions cannot be excluded, since the observed field-dependent variations are comparable to those arising from measurements at different positions on the sample (see Supporting Information, Figure S10). We also do not exclude the second-order magneto-optical birefringence, defined by the diagonal components of the anisotropic permittivity tensor. This effect leads to an antisymmetric dependence of the measured signals on the incident light polarization [50] but cannot be straightforwardly distinguished from all other mechanisms for photoelastic response.

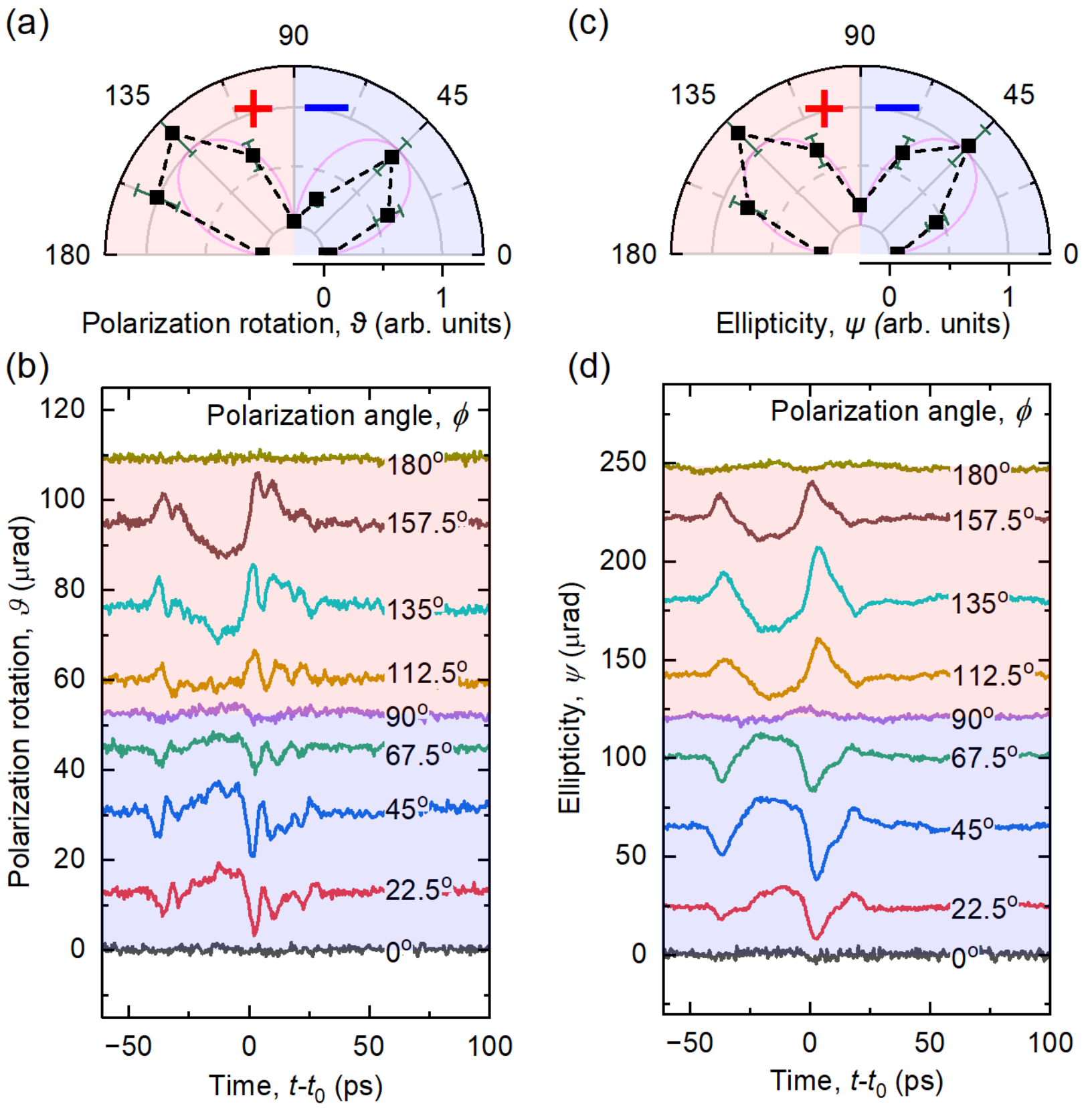

**Figure 3. (a, b) Polarization rotation $\vartheta(t)$ and (c, d) ellipticity modulation $\psi(t)$ measured as a function of the incident probe polarization angle $\phi$.** Panels (b, d) show the temporal signals, while panels (a, c) present the corresponding dependence of their amplitudes on the polarization angle $\phi$ in polar representation. The amplitude is defined as an integral of the trailing part of the signal, i.e., taken over the range of $t - t_0 \in [-10, 30]$ ps. The error bars represent relative standard deviation calculated using signals shown in Figure 2c. Light-blue ($0^o < \phi < 90^o$) and light-red ($90^o < \phi < 180^o$) shaded regions indicate the ranges of negative and positive amplitudes of the signals, respectively. The eye-guiding purple lines in (a, c) correspond to $|\sin(2\phi)|$.

## *Analysis and discussion*

Now we turn to the analysis and discussion of the experimental results. Our aim is to understand the conditions when $\vartheta(t)$ shows sharp picosecond-scale features. The first step in this analysis is to calculate the net spatial/temporal shape of the dynamical strain $\eta_\Sigma(z,t) = \eta_+(st - z) + \eta_-(st + z)$ in the $Mn_3Sn$ layer, where $\eta_+$ and $\eta_-$ are the strain waveforms propagating with the sound velocity $s$ toward the open surface ($z = 0$) of the layer and in the backward direction, respectively. In the case of a perfectly flat $Mn_3Sn$ surface at $z = 0$, the acoustic pulse is fully reflected with the phase changing by $\pi$ and finally, we get $\eta_\Sigma(z,t) = \eta_+(st - z) - \eta_+(st + z)$, which corresponds to the boundary condition $\eta_\Sigma(z = 0) = 0$ (for the surface topography characterization, see the Supporting Information, Section S1). The temporal profile of the mean strain $\bar{\eta}_\Sigma(t) = \Delta d(t)/d$, where $\Delta d$ is the strain-induced change of the $Mn_3Sn$ layer thickness. This curve shows two pulses (labeled *lead* and *trail* as in the experiment) with a temporal interval of 40 ps, and the widths of the pulses are 7 ps, and there are no picosecond peaks like those observed in the experiments.

At the next stage, we turn to the analysis of the optical response to dynamical strain $\eta_{\Sigma}(z,t)$ which modulates the dielectric function $\epsilon(z,t)$ in $Mn_3Sn$ layer. There are several possible microscopic mechanisms responsible for this modulation:

(i) The dynamical strain induces the shift of Weyl cones [2] in momentum space, thereby affecting the electron's optical conductivity. The chiral properties of $Mn_3Sn$ [51] may also manifest themselves in the optical reflection and be modulated by strain.

(ii) The presence of surface Fermi arc states on Weyl semimetal surfaces contributes to the optical conductivity, thereby affecting the system's optical response [52].

(iii) The strain-induced changes in the direction of locally ordered magnetic moments may contribute to $\epsilon(z,t)$ [49].

(iv) Finally, the changes in the energy of interband optical transitions due to the deformation potential may also play a role in the modulation of $\epsilon(z,t)$.

Despite the variety of possible mechanisms, there are specific features of the strain-induced modulation of $\epsilon(z,t)$, which are common to all of them and can be stated straightforwardly from the experiment, independently of the exact microscopic origin of photoelasticity. Indeed, the observation of any changes in probe polarization state induced by dynamical strain requires the anisotropy of the dielectric or photoelastic tensors in the $Mn_3Sn$ layer. The presence of the anisotropy is essential for further consideration, but unfortunately, there is no explicit information in the literature beyond the data on room-temperature optical parameters of $Mn_3Sn$ [53]. Our measurements of optical transmission and reflection under our experimental conditions at $T =$5 K give the values of the refractive indices $n_x \sim n_y \sim 0.6 + 3.0i$, with an accuracy of approximately 10%, which does not exclude moderate anisotropy of the dielectric function $\epsilon_0$. These values were obtained by fitting the measured optical reflectance and transmittance at 525 nm and 5 K. The experimental data, fitting procedure, and uncertainty estimates are presented in Supporting Information, Section S9. For the probe light incident normally along the -z direction and a longitudinal strain profile, we shall account for only $p_{xxzz}$ and $p_{yyzz}$ components of the photoelastic tensor. Usually, $p_{xxzz}$ and $p_{yyzz}$ are denoted by $p_{13}$ and $p_{23}$, respectively. These values are complex in the absorbing materials, and we present them as:

$$p_{13} = p_x e^{i\varphi_x} \text{ and } p_{23} = p_y e^{i\varphi_y} , \tag{1}$$

where the amplitudes $p_x \geq 0$ and $p_y \geq 0$ are real. The aim of the analysis is to find the possibility of forming picosecond pulses of photoelastic response by varying $p_{13}$ and $p_{23}$ with isotropic ($n_x =$ $n_y$) or moderately anisotropic $\epsilon_0$. We assume that the photoelastic parameters given by Eq. 1 are uniform along the $Mn_3Sn$. However, we do not exclude the role of the surface states that may play a significant role in the formation of photoelastic response. In the analysis, it requires including the dependence of dielectric function and photoelastic parameters of $Mn_3Sn$ on the distance from the surface. Such modelling without knowing the specific features of surface states in $Mn_3Sn$ would be too speculative, and we leave this for future studies.

In most conventional picosecond ultrasonic schemes, the analysis of the photoelastic response is limited to the calculations of the reflected light intensity. Corresponding analytical equations can be found elsewhere [38-40]. It is well known that there are two contributions to the strain-induced optical signal. The first one is governed exclusively by the photoelastic effect and described by the spatial overlap integral for the optical field inside the layer, and the permittivity $\epsilon(z,t)$ under the perturbation by $\eta_\Sigma(z,t)$. The second contribution includes the modulation of the total layer thickness by the acoustic pulse, when the optical response is governed by the mean strain $\bar{\eta}_\Sigma(t)$. These two contributions are also present in the analysis of Stokes parameters in the anisotropic case, and govern polarization rotation and ellipticity of the reflected light. The analytical equations in this case are too cumbersome, so we use numerical calculations based on the transfer-matrix formalism.

Before diving into the results of numerical simulations of THz photoelasticity in $Mn_3Sn$, we would like to point out three qualitative options when the photoelastic response possesses the picosecond-scale temporal features that enable the detection of the ultrafast changes of $\epsilon(z,t)$ induced by the THz acoustic pulse.

(i) The first option is the detection of dynamical strain $\eta_\Sigma(z,t)$ in a very thin layer. Then, the temporal resolution is limited by the time $\tau_d$ of propagation of acoustic phonons through the detection layer, $\tau_d = d/s$ . The best resolution of ~0.3 ps has been achieved using acoustic pulses in two-dimensional layers with a thickness $d < 1$ nm [23]. For our 30-nm-thick $Mn_3Sn$ layer $\tau_d \sim 7.5$ ps covers only the sub-THz range.

(ii) Picosecond temporal resolution for detecting an acoustic pulse may be realized in the system with a strong optical absorption. This method is often used in conventional metals [54] and semiconductors when the photon energy essentially exceeds the band gap [55,56]. Four solid curves in Figure 4b are the signals $\vartheta(t)$ simulated for various absorption depths $\delta$ and layer thicknesses $d \gg \delta$. It becomes apparent that achieving a resolution of ~1 ps requires a nanometer absorption depth. In our $Mn_3Sn$ layer, $\delta \sim 14$ nm, which gives a resolution of 3.7 ps in an infinitely thick layer; in a 30-nm layer, the resolution is even worse due to the noticeable contribution from the thickness modulation (see the dashed curve in Figure 4b).

(iii) The third option requires a specific combination of photoelastic constants, dielectric function, and the thickness of the layer. The peculiar combination lies in the interplay between the real and imaginary parameters, which are included in the overlap integral and result in a modulation of the phase relations of the light reflected from the surface and the strain-induced profile of $\epsilon(t, z)$. As a result of this interplay, the phase of the net photoelastic response becomes sensitive to the strain close to $z = 0$, which governs the signal in the case of a small absorption length (see the top curve in Figure 4b). In total, we may expect the picosecond peaks on a background of a broad photoelastic response governed by the mean strain in the $Mn_3Sn$ layer. In the past, picosecond-scale features in the photoelastic reflectivity response have been reported in experiments with W layers [57]. In those experiments, the temporal profile of the reflectivity response was modified by varying the probe wavelength. In contrast, our measurements reveal remarkably different temporal responses of polarization rotation and ellipticity at a fixed probe wavelength and under the exact same acoustic excitation. This temporal selectivity arises from different combinations of the complex optical and photoelastic parameters governing the two polarization observables.

Figures 4c and 4d show examples of simulated photoelastic responses and demonstrate its sensitivity to layer thickness and photoelastic parameters. First, we simulate the case with an isotropic dielectric function, i.e., $n_x = n_y = 0.6 + 3.0i$, and vary $p_{13}$ and $p_{23}$. For certainty, we keep $p_y = p_x = 0.05$ (see Eq.1). The lower curve in Figure 4c clearly shows picosecond peaks for corresponding values $\varphi_x$ and $\varphi_y$ in a thick layer, where the modulation of its thickness may be ignored. The next, second-from-the-bottom, curve in Figure 4c shows $\vartheta(t)$ for the same photoelastic parameters in a 30-nm layer. No picosecond peaks are observed in this case. By changing $\varphi_x$ and $\varphi_y$ significantly, we may get the peaks back (the second line from the top), but a further decrease in the thickness from 30 nm to 20 nm results in the disappearance of peaks. Figure 4d shows that no peaks are observed if we use the same parameters but simulate the ellipticity response $\psi(t)$. However, the peaks for the ellipticity may be easily realized for other sets of photoelastic parameters $p_{13}$ and $p_{23}$. More simulations show that the peaks may be found for several sets of photoelastic parameters; rather, the specific values are quite critical in each particular case. For more simulation results and information about the criticality of the parameter set for the observation of picosecond peaks in photoelastic response, see the Supporting Information, Section S3.

The main conclusion of the simulations presented in Figure 4c is that by varying photoelastic parameters it is possible to get picosecond peaks in the photoelastic response. This conclusion does not depend on the exact mechanism of photoelasticity, and the presented analysis can be easily extended to include contributions from surface states when the dielectric function and photoelastic parameters for $Mn_3Sn$ surface become available. However, measurements on films of two different thicknesses do not allow us to unambiguously distinguish between these contributions.

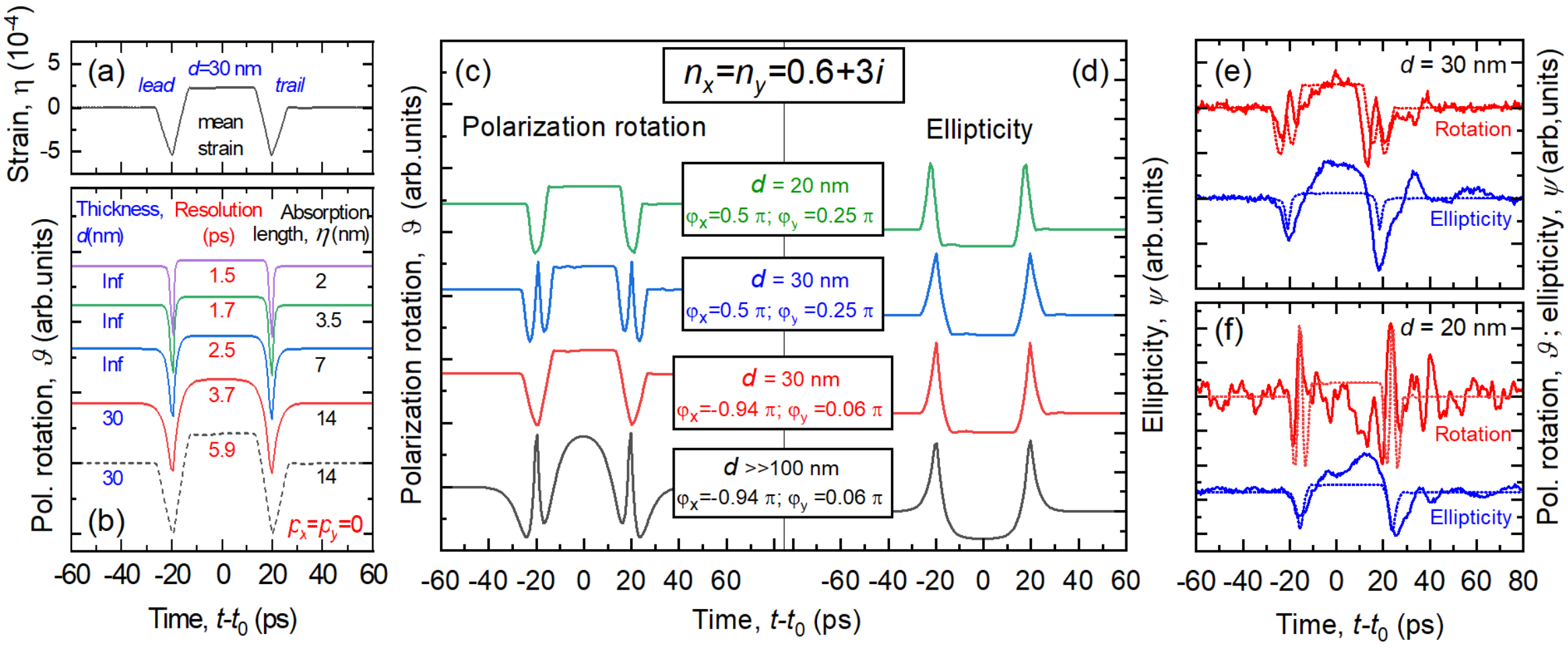

**Figure 4. Simulation results for THz photoelastic response in $Mn_3Sn$ layer.** (a) Temporal evolution of mean strain in the $Mn_3Sn$ layer. (b) Polarization rotation signals simulated for various thicknesses and absorption lengths: $n_x = n_y; Re\{n\} = 0.6$ ; $p_x = p_y = 1; \varphi_x = 0.225\pi; \varphi_y = 0.275\pi$. The lower dashed curve is the contribution from the thickness modulation:$p_x = p_y = 0$ and a slight anisotropy in $n$. (c) Polarization rotation signal simulated for isotropic $n$ and various layer thicknesses and photoelastic parameters, $p_x = p_y$=0.05; the lower (black) and second from the top (blue) curves show sharp picosecond-scale features. (d) Ellipticity signals simulated for the same parameters as in (c). (e) The measured (solid lines) and simulated (dotted lines) polarization rotation (red) and ellipticity (blue) signals for the 30-nm-thick layer; (f) the same as (e) but for the 20-nm-thick layer. The optical and photoelastic parameters for simulations in (e) and (f) are the same: $n_x = 0.6 + 3.7i$; $n_y = 0.6 + 3.0i$; $p_x = 0.095$; $p_y = 0.1$; $\varphi_x = 0.3\pi$; $\varphi_y = 0.22\pi$.

At the final stage of the discussion, we compare the simulated and experimental results. Qualitatively, we get the picosecond peaks in the polarization rotation experimental signals $\vartheta(t)$, while the ellipticity signals $\psi(t)$ are much smoother and do not show picosecond peaks in the leading part (see Figure 2). The attempt to find any combination of $p_{13}$ and $p_{23}$ for isotropic dielectric function $\epsilon_0$ (i.e. $n_x = n_y$) fails because of the opposite sign for $\psi(t)$ when $\vartheta(t)$ shows picosecond peaks (compare simulations in Figures 4c and 4d with the experimental Figures 2c and 2d, where the signs of $\vartheta(t)$ and $\psi(t)$ coincide). A certain agreement for both $\vartheta(t)$ and $\psi(t)$ between the experiment and simulations is possible to get if we vary $n_{x,y}$ out of the mean range of its uncertainty. Figure 4e demonstrates that the combination of photoelastic parameters (see the caption to Figure 4) that gives peaks for $\vartheta(t)$ in a 30-nm $Mn_3Sn$ layer, and the sign of $\psi(t)$ agrees with the experiment. The simulations for a 20-nm layer with the same $n_{x,y}$ and $p_{x,y}$ are shown in Figure 4f together with the experimental responses $\vartheta(t)$ and $\psi(t)$. The existence of picosecond peaks in the experimental $\vartheta(t)$ and its absence in $\psi(t)$ for the layers with two thicknesses are therefore qualitatively consistent with the simulations. Note that the refractive indices used in these simulations were adjusted to improve agreement with the four measured photoelastic signals obtained from the 20- and 30-nm-thick films. In particular, the imaginary part of the refractive index used in the simulations exceeds the experimentally estimated range. Therefore, the calculations should be regarded as a semi-quantitative description of the observed temporal features rather than a unique quantitative fit.

Comparison of experimental data with model simulations leads us to the qualitative conclusion that the anisotropy of the dielectric and/or photoelastic properties is required for the observation of picosecond peaks in the ultrafast photoelastic response to the THz acoustic excitation. This anisotropy may be a property of purely bulk or purely surface states or both of them. If the surface states play a significant role in the photoelastic response in the $Mn_3Sn$ layers, the bulk photoelastic properties become less critical. In this case, the THz photoelastic response may be expected to be similar to that of a very thin layer, which governs the near-surface response to THz acoustic excitation with sub-picosecond resolution. In particular, the electronic states near the Weyl points may contribute to the photoelastic response through strain-induced modifications of the electronic band structure [52]. In this case, an ultrafast near-surface contribution could interfere with the slower bulk response, producing picosecond-scale features in polarization rotation but not in ellipticity. However, given the multiband electronic structure of $Mn_3Sn$, our measurements cannot isolate the contribution of Weyl states or establish a topological origin of the observed response.

## Conclusion

In conclusion, we have measured the ultrafast photoelastic response to THz acoustic pulses in the kagome semimetal $Mn_3Sn$ and revealed the appearance of picosecond peaks in the measured signals when detecting changes in the polarization state of the reflected probe light. The temporal response depends on whether polarization rotation or ellipticity is measured. The ultrafast peaks detected in the temporal shapes of polarization rotation signals are attributed to a combination of phase-dependent contributions in the photoelastic effect that ultimately produce picosecond peaks in the photoelastic response to the THz acoustic pulse. We propose various specific mechanisms of photoelasticity. To reveal the role of the second-order magneto-optical contribution, experiments at higher magnetic fields are required. Similar experiments with THz phonons are possible to perform at higher temperatures up to 150 K (see Supporting Information, Section S5) when the first-order magneto-optical effects may come into play for samples with higher Mn concentration [58]. Using thinner substrates opens the perspective of room-temperature measurements in the remote geometry.

The observed picosecond-scale features demonstrate that the photoelastic response to THz acoustic excitation can exhibit picosecond temporal dynamics even in relatively thick $Mn_3Sn$ layers. This unusual photoelastic response may be related to the physical properties of $Mn_3Sn$ that distinguish it from conventional metals. As $Mn_3Sn$ is only one representative of the broader family of kagome metals, our results open a path toward probing their distinctive electronic and magnetic properties and exploring the possibilities of their ultrafast control using THz acoustics.

## Methods

### *Samples*

The thin $Mn_{3.05}Sn_{0.95}$ films (denoted as $Mn_3Sn$ across the text for simplicity) are deposited using magnetron sputtering onto a single-crystalline MgO(110) substrate. The stack structure consists of three parts, i.e., a [W (2 nm)/Ta(3 nm)] underlayer, a 20- or 30-nm-thick $Mn_3Sn$ layer, and a cap [MgO (1.3 nm)/Ru (0.5 nm)] layer. The samples are deposited at 400 °C and annealed at 500 °C for an hour. The crystal structure of the $Mn_3Sn$ layer is verified using X-ray diffraction (XRD). The fabrication and characterization of our $Mn_3Sn$ thin films have been extensively documented in the previous studies; see, e.g., Refs. 58, 67, and 67.

### *Pump-probe technique*

To measure the strain-induced modulation of polarization rotation $\vartheta(t)$ and ellipticity $\psi(t)$, we use the ASOPS-based pump-probe experimental scheme with two synchronized 80-MHz laser oscillators described in detail elsewhere [47]. As shown in Figure 1b, the sample is excited from the rear side by 100-fs pump pulses at a central wavelength of 780 nm, focused to a spot with a diameter of 2.25 μm ($1/e^2$ level) and reaching a maximum fluence of 20 $mJ/cm^2$. The probe pulses with a central wavelength of 525 nm are focused onto the front surface to a spot with a diameter of 2 μm ($1/e^2$ level) and a fluence of 1.2 $mJ/cm^2$, opposite the pump spot.

We use a non-polarizing beamsplitter (2) and a half-waveplate (1) to control the orientation of the polarization plane of the incident probe pulses as shown in Figure 1c. Note that all the angles in the system, including light polarization and alignment of the fast axes of waveplates, are counted from the x-axis toward the y-axis, counterclockwise, when viewing toward the sample along the negative z-direction (front view in Figure 1). Positive ellipticity $\psi(t)$ corresponds to counter-clockwise rotation of the electric field vector in the xy plane in the same arrangement.

The probe pulses reflected from the sample pass through the same half-waveplate (1), nearly restoring vertical polarization. In the first configuration, we measure the dynamically induced polarization rotation $\vartheta(t)$. To do so, we use a half-waveplate (2) aligned to balance the differential DC signal. This also allows us to compensate for the static polarization rotation caused by the sample's optical anisotropy. In the second configuration, we measure the dynamic ellipticity modulation $\psi(t)$. In this case, we first balance the signal using a half-waveplate (2), as described before, and then add a quarter-waveplate (3) adjusted to rebalance the signal and compensate for the static ellipticity induced by the sample; see Supporting Information, Section S4, for details. Both the dynamic polarization rotation and the ellipticity modulation in the two configurations are proportional to the AC differential signal detected by the balanced detector (5): $\vartheta(t) \cong -\frac{1}{2}\frac{V_1(t)}{V_{DC}}$, $\psi(t) \cong -\frac{1}{2}\frac{V_2(t)}{V_{DC}}$. where $V_{DC}$ is the DC voltage measured when all the light is directed toward the positive diode, while $V_1(t)$ and $V_2(t)$ are the AC balance signals measured in the two arrangements described above.

A constant external magnetic field of 0.5 T was applied during the measurements as a precaution against possible variations in the local magnetic configuration. However, the formation of a single-domain magnetic state or magnetic-state reversal was not independently established under our experimental conditions (see Figure 2b and Supporting Information, Section S10).

### *Photoelastic parameters*

The anisotropic photoelastic response of the $Mn_3Sn$ layer is introduced through the photoelastic tensor, which is related to the strain-induced changes of the inverse dielectric permittivity tensor [60]. Assuming a diagonal dielectric permittivity tensor, the corresponding longitudinal strain-induced variations of the permittivity components are given by

$$\Delta\varepsilon_{xx} = -\varepsilon_{xx}^2 p_{xxzz}\eta_{zz} \stackrel{\text{def}}{=} -\varepsilon_{xx}^2 p_x e^{i\varphi_x}\eta_{zz},$$

$$\Delta\varepsilon_{yy} = -\varepsilon_{yy}^2 p_{yyzz}\eta_{zz} \stackrel{\text{def}}{=} -\varepsilon_{yy}^2 p_y e^{i\varphi_y}\eta_{zz}.$$

### *Simulating the anisotropic acousto-optical response*

The simulation of the acousto-optical response in an anisotropic sample consists of several consecutive steps. First, we perform simulations of the nonlinear pump fluence-dependent propagation of the bipolar strain pulse generated in the Ti transducer through the MgO substrate using the KdV-Burgers equation [46]. Then, we calculate the spatio-temporal evolution of the displacement and strain induced by the pulse injected into the $Mn_3Sn$ film by solving the elastic equation. Afterward, we use the transfer matrix method with a spatial precision of 0.8 nm to simulate the time-dependent field reflectivity coefficients for x- and y-polarized light, $r_x(t)$ and $r_y(t)$ respectively, from the sample in the presence of the dynamical strain [61]. Finally, we derive strain-induced polarization rotation $\vartheta(t)$, and ellipticity $\psi(t)$ signals from the simulated complex reflectivity components using the Stokes formalism [61]. In the simulations, we use the following parameters for MgO and $Mn_3Sn$: sound velocities $s_{\mathrm{MgO}} = 9.96$ km/s (calculated from the measured delay), $s_{\mathrm{Mn3Sn}} = 4.7$ km/s [62,63], mass densities $\rho_{MgO}$=3600 kg/$m^3$ [64] and $\rho_{\mathrm{Mn3Sn}}$=7900 kg/$m^3$ [63], and refractive indices $n_{\mathrm{MgO}} = 1.74$ [65] and $n_{\mathrm{Mn3Sn}} = 0.6 + 3\mathrm{i}$. The same value of the $Mn_3Sn$ refractive index for x- and y-polarized light was obtained with ~10% accuracy by simultaneously fitting the simulated optical transmittance and reflectance of the sample to the respective measured values, as decsribed in Supporting Information, Section S9.

## Acknowledgements

We are thankful to T. Kushel, I. Eremin, and I. Iorsh for fruitful discussions. A.K.S. and A.V.S. acknowledge TU Dortmund University core funds. A.R. and Z.W. acknowledge support by the European Research Council (ERC) under the Horizon 2020 research and innovation programme, Grant Agreement No. 950560 (DynaQuanta). Work of L.E.G. was funded by the German Research Foundation (DFG) as part of the German Excellence Strategy – EXC3112/1 – 533767171 (Center for Chiral Electronics). A.V.A. acknowledges the Alexander von Humboldt Foundation.

## Conflict of Interest

The authors declare no conflict of interest.

## Data Availability Statement

The data that support the findings of this study are available from the corresponding author upon reasonable request.

**Supporting Information file includes:** S1. Atomic force microscopy of the sample surface; S2. Account for the contribution from the buffer layers; S3. Criticality of parameters for picosecond-scale features; S4. Detection of polarization rotation and ellipticity modulation; S5. Temperature dependence of the photoelastic response of 30-nm Mn3Sn film; S6. Reflectivity modulation versus polarization rotation signals; S7. Dependence of the photoelastic response on probe fluence; S8. The role of additional nanometer layers; S9. Estimation of the uncertainty in the extracted optical constants; S10. Reproducibility and magnetic-field dependence of the photoelastic response.

## References

1. S. Nakatsuji, N. Kiyohara, and T. Higo, "Large anomalous Hall effect in a non-collinear antiferromagnet at room temperature", *Nature* 527 (2015): 212–215, https://doi.org/10.1038/nature15723

2. K. Kuroda, T. Tomita, M. T. Suzuki, et al. "Evidence for magnetic Weyl fermions in a correlated metal", *Nature Mater.* 16 (2017): 1090–1095, https://doi.org/10.1038/nmat4987

3. M. Ikhlas, T. Tomita, T. Koretsune, et al., "Large anomalous Nernst effect at room temperature in a chiral antiferromagnet", *Nature Phys.* 13 (2017): 1085–1090, https://doi.org/10.1038/nphys4181

4. L. Ye, M. Kang, J. Liu, et al., "Massive Dirac fermions in a ferromagnetic kagome metal", *Nature* 555 (2018): 638–642 (2018), https://doi.org/10.1038/nature25987

5. J. X. Yin, B. Lian, and M. Z. Hasan, "Topological kagome magnets and superconductors", *Nature* 612 (2022): 647–657, https://doi.org/10.1038/s41586-022-05516-0

6. T. Jungwirth, X. Marti, P. Wadley, and J. Wunderlich, "Antiferromagnetic spintronics", *Nature Nanotech.* 11 (2016): 231–241, https://doi.org/10.1038/nnano.2016.18

7. V. Baltz, A. Manchon, M. Tsoi, T. Moriyama, T. Ono, and Y. Tserkovnyak, "Antiferromagnetic spintronics", *Rev. Mod. Phys.* 90 (2018), 015005: https://doi.org/10.1103/RevModPhys.90.015005

8. J. Han, R. Cheng, L. Liu, H. Ohno, S. Fukami, “Coherent antiferromagnetic spintronics,” *Nature Materials* **22**, 684–695 (2023). https://doi.org/10.1038/s41563-023-01492-6

9. D. Kong, A. Kovács, M. Charilaou, M. Altthaler, L. Prodan, V. Tsurkan, et al., "Strain Engineering of Magnetic Anisotropy in the Kagome Magnet $Fe_3Sn_2$", *ACS Nano* 19 (2025): 8142–8151, https://doi.org/10.1021/acsnano.4c16603

10. M. Ikhlas, S. Dasgupta, F. Theuss, T. Higo, Shunichiro Kittaka, B. J. Ramshaw, et al., "Piezomagnetic switching of the anomalous Hall effect in an antiferromagnet at room temperature", *Nat. Phys.* 18 (2022): 1086–1093, https://doi.org/10.1038/s41567-022-01645-5

11. V. Temnov, C. Klieber, K. Nelson, et al. "Femtosecond nonlinear ultrasonics in gold probed with ultrashort surface plasmons", *Nat. Commun.* 4 (2013): 1468, https://doi.org/10.1038/ncomms2480

12. M. R. Armstrong, E. J. Reed, K. Y. Kim, J. H. Glownia, W. M. Howard, E. L. Piner, J. C. Roberts, "Observation of terahertz radiation coherently generated by acoustic waves" *Nat. Phys.* 5 (2009): 285-288, https://doi.org/10.1038/nphys1219

13. A. Dunn, C. Poyser, P. Dean, A. Demić, A. Valavanis, D. Indjin, et al., "High-speed modulation of a terahertz quantum cascade laser by coherent acoustic phonon pulses", *Nat. Commun.* 11 (2020): 835, https://doi.org/10.1038/s41467-020-14662-w

14. S.-H. Park, S. Lee, K. Ishioka, C. J. Stanton, C.-S. Kee, A. Beyer, et al.,"Terahertz radiation from propagating acoustic phonons based on deformation potential coupling", *Opt. Express* 30 (2022): 23544-23555, https://doi.org/10.1364/OE.460471

15. E. S. K. Young, A. V. Akimov, M. Henini, L. Eaves, and A. J. Kent, "Subterahertz Acoustical Pumping of Electronic Charge in a Resonant Tunneling Device", *Phys. Rev. Lett.* 108 (2012): 226601, https://doi.org/10.1103/PhysRevLett.108.226601

16. T. Czerniuk, D. Wigger, A. V. Akimov, C. Schneider, M. Kamp, S. Höfling, et al., "Picosecond Control of Quantum Dot Laser Emission by Coherent Phonons", *Phys. Rev. Lett.* 118 (2017): 133901, https://doi.org/10.1103/PhysRevLett.118.133901

17. M. Kuniej, P. Machnikowski, and M. Gawełczyk, "Hybrid acousto-optical swing-up state control in a quantum dot", *npj Quantum Inf. 11* (2025): 161, https://doi.org/10.1038/s41534-025-01103-z

18. A. V. Scherbakov, P. J. S. van Capel, A. V. Akimov, J. I. Dijkhuis, D. R. Yakovlev, T. Berstermann, and M. Bayer, "Chirping of an Optical Transition by an Ultrafast Acoustic Soliton Train in a Semiconductor Quantum Well", *Phys. Rev. Lett.* 99 (2007): 057402, https://doi.org/10.1103/PhysRevLett.99.057402

19. I. Carraro-Haddad, D. L. Chafatinos, A. A. Reynoso, A. E. Bruchhausen, A. S. Kuznetsov, K. Biermann, P. V. Santos, G. Usaj, and A. Fainstein, "Shapiro Resonances in Mechanically Modulated Exciton-Polariton Josephson Junctions", *Phys. Rev. Lett.* 136 (2026): 026901, https://doi.org/10.1103/kgz6-g8x3

20. C. Brüggemann, A. V. Akimov, A. V. Scherbakov, et al. "Laser mode feeding by shaking quantum dots in a planar microcavity. *Nature Photon.* 6 (2012): 30–34, https://doi.org/10.1038/nphoton.2011.269

21. Ia. A. Mogunov, F. Fernández, S. Lysenko, A. J. Kent, A. V. Scherbakov, A. M. Kalashnikova1, and A.V. Akimov, "Ultrafast Insulator-Metal Transition in $VO_2$ Nanostructures Assisted by Picosecond Strain Pulses". *Phys. Rev. Applied* 11 (2019): 014054, https://doi.org/10.1103/PhysRevApplied.11.014054

22. V. Temnov, "Ultrafast acousto-magneto-plasmonics", *Nature Photon.* 6 (2012): 728–736, https://doi.org/10.1038/nphoton.2012.220

23. Y. Yoon, Z. Lu, C. Uzundal, et al., "Terahertz phonon engineering with van der Waals heterostructures", *Nature* 631 (2024), 771–776, https://doi.org/10.1038/s41586-024-07604-9

24. A. V. Scherbakov, A. S. Salasyuk, A. V. Akimov, X. Liu, M. Bombeck, C. Brüggemann, et al. "Coherent Magnetization Precession in Ferromagnetic (Ga,Mn)As Induced by Picosecond Acoustic Pulses", *Phys. Rev. Lett.* 105 (2010): 117204, https://doi.org/10.1103/PhysRevLett.105.117204

25. J.-W. Kim, M. Vomir, and J.-Y. Bigot, "Ultrafast Magnetoacoustics in Nickel Films", *Phys. Rev. Lett.* 109 (2012): 166601, https://doi.org/10.1103/PhysRevLett.109.166601

26. M. Bombeck, A. S. Salasyuk, B. A. Glavin, A. V. Scherbakov, C. Brüggemann, D. R. Yakovlev, et al., "Excitation of spin waves in ferromagnetic (Ga,Mn)As layers by picosecond strain pulses", *Phys. Rev. B* 85 (2012): 195324, https://doi.org/10.1103/PhysRevB.85.195324

27. J. Janušonis, C. L. Chang, T. Jansma, A. Gatilova, V. S. Vlasov, A. M. Lomonosov, et al., "Ultrafast magnetoelastic probing of surface acoustic transients", *Phys. Rev. B* 94 (2016): 024415 https://doi.org/10.1103/PhysRevB.94.024415

28. J.-W. Kim, and J.-Y. Bigot, "Magnetization precession induced by picosecond acoustic pulses in a freestanding film acting as an acoustic cavity", *Phys. Rev. B* 95 (2017); 144422, https://doi.org/10.1103/PhysRevB.95.144422

29. M. Jaris, W. Yang, C. Berk, and H. Schmidt, "Towards ultraefficient nanoscale straintronic microwave devices", *Phys. Rev. B* 101 (2020), 214421 https://doi.org/10.1103/PhysRevB.101.214421

30. D. D. Yaremkevich, A. V. Scherbakov, L. De Clerk, et al., "On-chip phonon-magnon reservoir for neuromorphic computing", *Nat Commun.* 14 (2023), 8296, https://doi.org/10.1038/s41467-023-43891-y

31. I. A. Filatov, I.A., P. I. Gerevenkov, A. V. Azovtsev, V. A. Kovaleva, N. E. Khokhlov, and A. M. Kalashnikova, "Magnon-Cherenkov effect from a picosecond strain pulse", *Nat. Phys.* 22 (2026): 252–258, https://doi.org/10.1038/s41567-025-03137-8

32. C. Berk, M. Jaris, W. Yang, S. Dhuey, S. Cabrini, and H. Schmidt, "Strongly coupled magnon–phonon dynamics in a single nanomagnet", *Nat Commun.* 10 (2019), 2652, https://doi.org/10.1038/s41467-019-10545-x

33. F. Godejohann, A. V. Scherbakov, S. M. Kukhtaruk, A. N. Poddubny, D. D. Yaremkevich, M. Wang, et al., "Magnon polaron formed by selectively coupled coherent magnon and phonon modes of a surface patterned ferromagnet", *Phys. Rev. B* 102 (2020): 144438, https://doi.org/10.1103/PhysRevB.102.144438

34. T. Hioki, Y. Hashimoto, and E. Saitoh, "Coherent oscillation between phonons and magnons", *Commun. Phys.* 5 (2022): 115, https://doi.org/10.1038/s42005-022-00888-1

35. A. S. Salasyuk, A. V. Rudkovskaya, A. P. Danilov, B. A. Glavin, S. M. Kukhtaruk, M. Wang, et al., "Generation of a localized microwave magnetic field by coherent phonons in a ferromagnetic nanograting", Phys. Rev. B 97 (2018): 060404, https://doi.org/10.1103/PhysRevB.97.060404

36. K. Uchida, H. Adachi, T. An, H. Nakayama, M. Toda, B. Hillebrands, et al., "Acoustic spin pumping: Direct generation of spin currents from sound waves in $Pt/Y_3Fe_5O_{12}$ hybrid structures" *J. Appl. Phys.* 111 (2012): 053903, https://doi.org/10.1063/1.3688332

37. E. Rongione, O. Gueckstock, M. Mattern, O. Gomonay, H. Meer, C. Schmitt, et al., "Emission of coherent THz magnons in an antiferromagnetic insulator triggered by ultrafast spin–phonon interactions", *Nat Commun.* 14 (2023): 1818, https://doi.org/10.1038/s41467-023-37509-6

38. C. Thomsen, H. T. Grahn, H. J. Maris, and J. Tauc, “Surface generation and detection of phonons by picosecond light pulses”, *Phys. Rev. B* 34 (1986): 4129–4138, https://doi.org/10.1103/PhysRevB.34.4129

39. P. Ruello, and V. E. Gusev, “Physical mechanisms of coherent acoustic phonons generation by ultrafast laser action”, *Ultrasonics* 56 (2015): 21–35, https://doi.org/10.1016/j.ultras.2014.06.004

40. O. Matsuda, M. C. Larciprete, R. Li, R. Voti, and O. B. Wright, “Fundamentals of picosecond laser ultrasonics”, *Ultrasonics* 56 (2015): 3–20, https://doi.org/10.1016/j.ultras.2014.06.005

41. M. Mattern, J.-E. Pudell, K. Dumesnil, A. von Reppert, and M. Bargheer, "Towards shaping picosecond strain pulses via magnetostrictive transducers", *Photoacoustics* 30 (2023): 100463, https://doi.org/10.1016/j.pacs.2023.100463.

42. Y. Takeuchi, Y. Sato, Y. Yamane, J.-Y. Yoon, Y. Kanno, T. Uchimura, et al., "Electrical coherent driving of chiral antiferromagnet", *Science 389* (2025): 830-834, https://doi.org/10.1126/science.ado1611

43. T.Uchimura, J. Han, P. Tang, J.-Y. Yoon, Y. Takeuchi, Y. Yamane, et al., "Unconventional Spin Hall Magnetoresistance in Noncollinear Antiferromagnet/Heavy-Metal Stacks", *Phys. Rev. Lett.* 134 (2025): 096701, https://doi.org/10.1103/PhysRevLett.134.096701

44. K. Nihei, T. Uchimura, J. Han, K. Gasm, S. Kanai, H. Ohno, et al., "Temperature dependence of current-induced switching in thin epitaxial films of $Mn_3Sn$: Revealing the dominant role of spin–orbit torque", *Appl. Phys. Lett.* 127 (2025): 132406, https://doi.org/10.1063/5.0294438

45. J. Y. Yoon, P. Zhang, C. T. Chou, et al., "Handedness anomaly in a non-collinear antiferromagnet under spin–orbit torque", *Nat. Mater*. 22 (2023): 1106–1113, https://doi.org/10.1038/s41563-023-01620-2

46. W Singhsomroje and H. J. Maris, "Generating and detecting phonon solitons in MgO using picosecond ultrasonics", *Phys. Rev. B* 69 (2004): 174303, https://doi.org/10.1103/PhysRevB.69.174303

47. A. D. Carr, C. Ruppert, A. K. Samusev, G. Magnabosco, N. Vogel, et al., "Enhanced Photon–Phonon Interaction in WSe2 Acoustic Nanocavities", *ACS Photonics* 11 (2024): 1147–1155, https://doi.org/10.1021/acsphotonics.3c01601

48. I. A. Mogunov, S. Lysenko, A. E. Fedianin, F. E. Fernández, A. Rúa, A. J. Kent, et al., "Large non-thermal contribution to picosecond strain pulse generation using the photo-induced phase transition in $VO_2$", *Nat Commun* 11 (2020); 1690, https://doi.org/10.1038/s41467-020-15372-z

49. S. Miwa, S. Iihama, T. Nomoto, T. Tomita, T. Higo, M. Ikhlas, et al., "Giant Effective Damping of Octupole Oscillation in an Antiferromagnetic Weyl Semimetal", *Small Sci.* 1 (2021): 2000062, https://doi.org/10.1002/smsc.202000062

50. H. C. Zhao, H. Xia, S. Hu, Y. Y. Lv, Z. R. Zhao, J. He, et al. "Large ultrafast-modulated Voigt effect in noncollinear antiferromagnet Mn3Sn", *Nat Commun* 12 (2021): 5266, https://doi.org/10.1038/s41467-021-25654-9

51. T. Chen, T. Tomita, S. Minami, et al. "Anomalous transport due to Weyl fermions in the chiral antiferromagnets $Mn_3$ X = Sn, Ge", *Nat Commun* 12(2021): 572, https://doi.org/10.1038/s41467-020-20838-1

52. Q. Chen, A. R. Kutayiah, I. Oladyshkin, M. Tokman, and A. Belyanin, "Optical properties and electromagnetic modes of Weyl semimetals", *Phys. Rev. B* 99 (2019): 075137, https://doi.org/10.1103/PhysRevB.99.075137

53. D. Gao, T. Yang, F. Tang, J. Su, W. Yang, D. Deng, et al., "Anisotropic optical and magneto-optical properties of antiferromagnetic Weyl semimetal $Mn_3Sn$ epitaxial thin films", *APL Mater.* 12 (2024); https://doi.org/10.1063/5.022544

54. T. Saito, O. Matsuda, and O. B. Wright, "Picosecond acoustic phonon pulse generation in nickel and chromium", *Phys. Rev. B* 67 (2003): 205421, https://doi.org/10.1103/PhysRevB.67.205421

55. C. He, O. Ristow, M. Grossmann, D. Brick, Y. Guo, M. Schubert, et al., "Acoustic waves undetectable by transient reflectivity measurements", *Phys. Rev. B* 95 (2017): 184302, https://doi.org/10.1103/PhysRevB.95.184302

56. C. L. Poyser, W. B. York, D. Srikanthreddy, B. A. Glavin, T. L. Linnik, R. P. Campion, et al., "Phonon Spectroscopy with Chirped Shear and Compressive Acoustic Pulses", *Phys. Rev. Lett.* 119 (2017): 255502, https://doi.org/10.1103/PhysRevLett.119.255502

57. A. Devos and C. Lerouge, "Evidence of Laser-Wavelength Effect in Picosecond Ultrasonics: Possible Connection With Interband Transitions", *Phys. Rev. Lett.* 86 (2001): 2669, https://doi.org/10.1103/PhysRevLett.86.2669

58. K. Gas, J.-Y. Yoon, Y. Sato, H. Kubota, P. Dłużewski, S. Kret, J. Z. Domagala, et al. , Magnetic phase diagram of $Mn_{3+x}Sn_{1-x}$ epitaxial thin films: Extending the anomalous Hall effect to low temperatures via intrinsic alloying, *APL Mater.* 13 (2025): 041105, https://doi.org/10.1063/5.0254918

59. Li, X., Collignon, C., Xu, L., Zuo, H., Cavanna, A., Gennser, U., Mailly, et al., “Chiral domain walls of $Mn_3Sn$ and their memory”, *Nat. Comm. 10*(2019): 3021, https://doi.org/10.1038/s41467-019-10815-8

60. J. F. Nye, *Physical properties of crystals: their representation by tensors and matrices*, Oxford: Clarendon Press, 1985.

61. M. Born and E. Wolf, *Principles of Optics*, Oxford: Pergamon Press, 1986

62. F. Theuss, S. Ghosh, T. Chen, O. Tchernyshyov, S. Nakatsuji, and B. J. Ramshaw, “Strong magnetoelastic coupling in $Mn_3X$ (X= Ge, Sn)”, *Phys. Rev. B*, 105 (2022): 174430, https://doi.org/10.1103/PhysRevB.105.174430

63. X. Chen and Z. Z. Lin, “Efficient Nitrogen Reduction on Weyl Antiferromagnet $Mn_3Sn$”, *Chem. Phys. Chem.* 25 (2024): 202300451, https://doi.org/10.1002/cphc.202300451

64. W. M. Haynes, CRC Handbook of Chemistry and Physics (92nd ed.). CRC Press, 2011.

65. R. E. Stephens and I. H. Malitson, “Index of refraction of magnesium oxide”, Journal of Research of the National Bureau of Standards, 49 (1952): 249-252.

66. Y. Takeuchi, Y. Yamane, J. Y. Yoon, R. Itoh, B. Jinnai, S. Kanai, J. I. Ieda, S. Fukami, and H. Ohno, "Chiral-spin rotation of non-collinear antiferromagnet by spin–orbit torque," Nat. Mat., 20 (2021): 1364-1370, https://doi.org/10.1038/s41563-021-01005-3

67. J. Han, T. Uchimura, Y. Araki, J.Y. Yoon, Y. Takeuchi, Y. Yamane, S. Kanai, J.I. Ieda, H. Ohno, and S. Fukami, "Room-temperature flexible manipulation of the quantum-metric structure in a topological chiral antiferromagnet, " Nat. Phys., 20 (2024): 1110-1117, https://doi.org/10.1038/s41567-024-02476-2

**Supporting Information**

# Picosecond photoelastic response to terahertz coherent phonons in kagome semimetal $Mn_3Sn$.

Anton K. Samusev[1*], Andrey V. Akimov[1,2], Anneke Reinold[1], Tomohiro Uchimura[3,4], Siyu Duan[1], Tim Modrow[1], Leonid E. Golub[5], Dirk Schemionek[1], Steven Nicolai[1], Jörg Debus[1,6], Manfred Bayer[1], Shunsuke Fukami[3], Zhe Wang[1], Alexey V. Scherbakov[1,6]

[1]*Department of Physics, TU Dortmund University, Otto-Hahn-Str. 4a, 44227 Dortmund, Germany*
[2]*School of Physics and Astronomy, University of Nottingham, University Park NG7 2RD, United Kingdom*
[3]*Research Institute of Electrical Communication, Tohoku University, Sendai, Japan*
[4]*Graduate School of Engineering, Tohoku University, Sendai, Japan*
[5]*Institute of Theoretical Physics and Halle-Berlin-Regensburg Cluster of Excellence CCE, University of Regensburg, 93040 Regensburg, Germany*
[6]*Dortmund Center for Advanced Exploration of Dynamics Across Limits Using Spectroscopy (DAEDALUS), TU Dortmund University, Otto-Hahn-Str. 4a, 44227 Dortmund, Germany*

[*]*Corresponding author: anton.samusev@tu-dortmund.de*

## S1. Atomic force microscopy of the sample surface

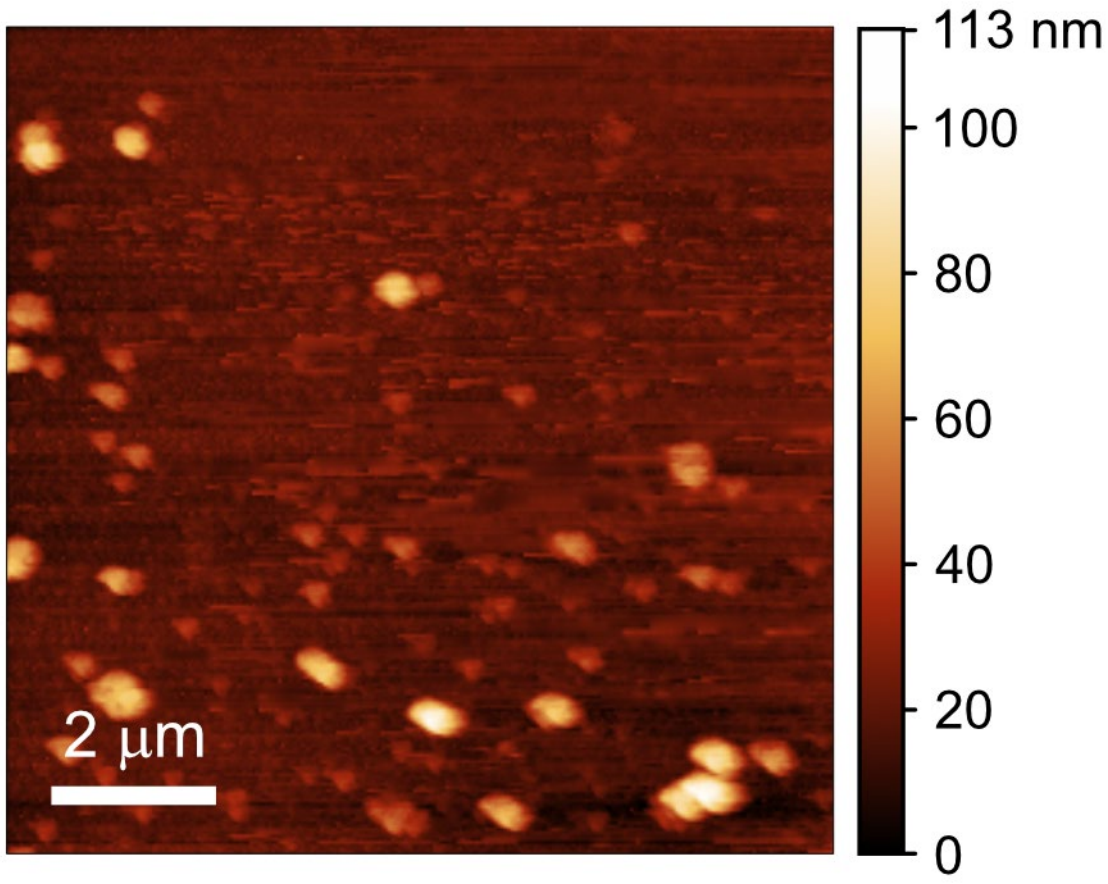

**Figure S1.** Surface topography of the sample with a 30-nm-thick $Mn_3Sn$ layer.

Figure S1 shows a typical 10 x 10 $um^2$ scan of the sample topography. The average surface roughness (root-mean-square deviation of the measured height) is 1.6 nm, ensuring efficient reflection of acoustic waves. The surface also contains individual 50-100-nm particles, most probably originating from condensation during multiple cooling cycles of the sample. We avoided sample areas that would affect the measured signals during the pump-probe experiment.

## S2. Account for the contribution from the buffer layers

The studied samples have additional internal Ta (3 nm) and W (2 nm) buffer layers between the MgO substrate and the $Mn_3Sn$ film that may give rise to additional vibrations after strain-pulse excitation due to acoustic mismatch between the layers and the substrate. The thin MgO and Ru layers at the open surface have little effect on the temporal acoustic response and are neglected.

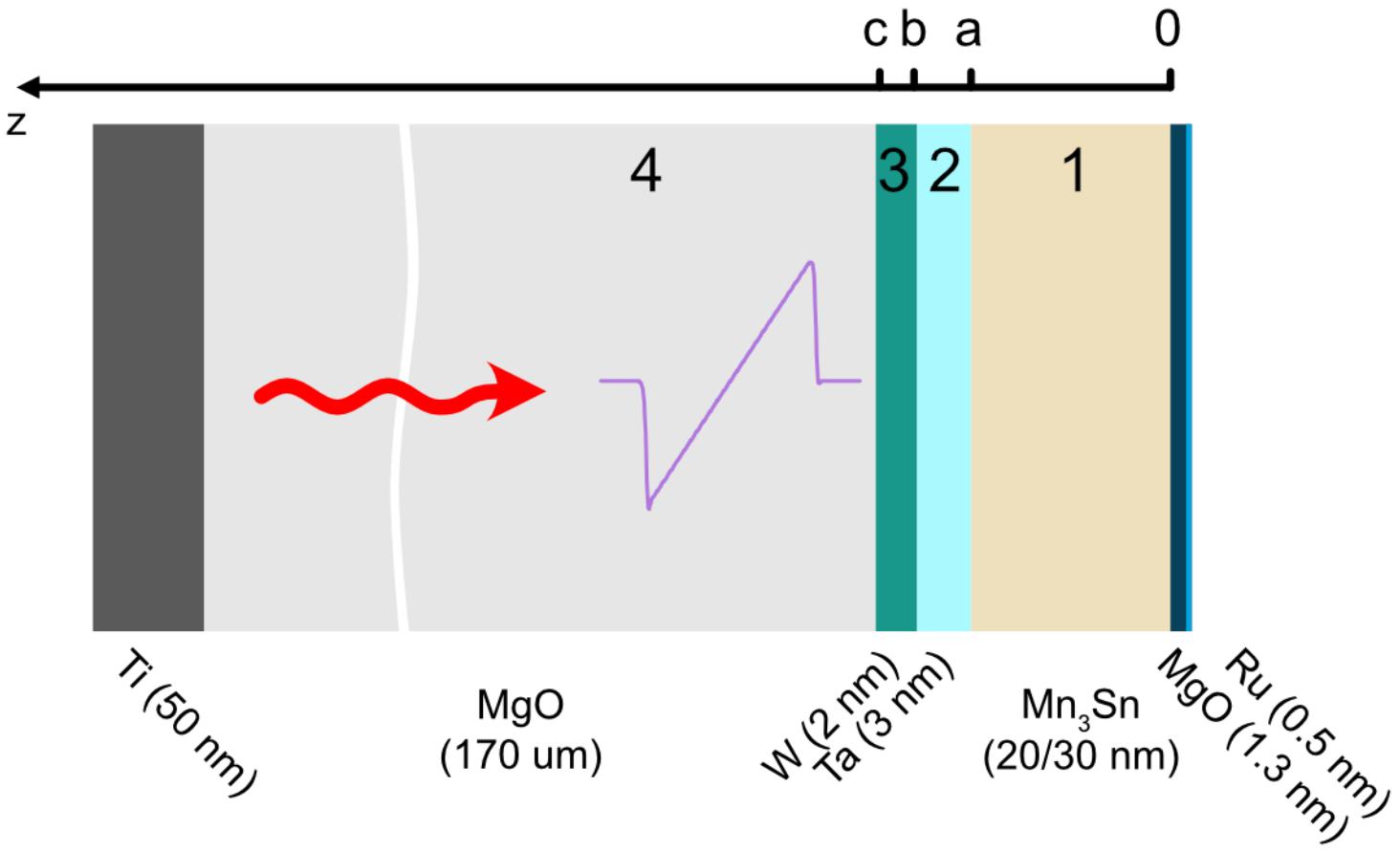

**Figure S2.** Multilayer structure of the samples, including technological layers.

In the calculations, we include technological layers of Ta and W (see Fig. S2) using the following elastic parameters (sound velocity and mass density, respectively):

For Ta: $s_2$=4100 m/c; $\rho_2 = 16700$ kg/m$^3$.

For W: $s_3 =$5400 m/c; $\rho_3 =$19250 kg/m$^3$.

For MgO: $s_4$=9960 m/c; $\rho_4 = 3640$ kg/m$^3$.

Elastic constants read: $c_i = s_i^2 \rho_i$. Elastic equation for the Fourier components of displacement $\tilde{u}_i(\omega, x)$ reads:

$$\frac{d^2 \tilde{u}_i(\omega, x)}{dz^2} + \frac{\omega^2}{{s_i}^2} \tilde{u}_i(\omega, z) = 0.$$

Solution for displacement in regions (1), (2), and (3)

$$\tilde{u}_i(\omega, z) = A_i \cos(k_i z) + B_i \sin(k_i z),$$

where $k_i = \frac{\omega}{v_i}$ represents the wavevector.

Solution for strain $\tilde{\eta}_i(\omega, z)$:

$$\tilde{\eta}_i(\omega, z) = -A_i k_i \sin(k_i z) + B_i k_i \cos(k_i z)$$

Boundary conditions at the open surface result in zero strain at $x = 0$. Consequently, $B_1$=0. The solution for the displacement in the region (4) reads:

$$\tilde{u}_4(\omega, z) = A_4 e^{ik_4 z} + A_0 e^{-ik_4 z}$$

$$\tilde{\eta}_4(\omega, z) = iA_4 k_4 e^{ik_4 z} - iA_0 k_4 e^{-ik_4 z},$$

where $A_0$ is the Fourier amplitude of the displacement in the excitation pulse propagating from the substrate towards the open surface.

The other boundary conditions result in the following relations:

At $z = a$:

$$A_1 \cos(k_1 a) + B_1 \sin(k_1 a) - A_2 \cos(k_2 a) - B_2 \sin(k_2 a) = 0,$$

$$-c_1 A_1 k_1 \sin(k_1 a) + c_1 B_1 k_1 \cos(k_1 a) + c_2 A_2 k_2 \sin(k_2 a) - c_2 B_2 k_2 \cos(k_2 a) = 0.$$

At $z = b$:

$$A_2 \cos(k_2 b) + B_2 \sin(k_2 b) - A_3 \cos(k_3 b) - B_3 \sin(k_3 b) = 0,$$

$$-c_2 A_2 k_2 \sin(k_2 b) + c_2 B_2 k_2 \cos(k_2 b) + c_3 A_3 k_3 \sin(k_3 b) - c_3 B_3 k_3 \cos(k_3 b) = 0.$$

At $z = c$:

$$A_3 \cos(k_3 c) + B_3 \sin(k_3 c) - A_4 e^{ik_4 c} = A_0 e^{-ik_4 x},$$

$$-c_3 A_3 k_3 \sin(k_3 c) + c_3 B_3 k_3 \cos(k_3 c) - ic_4 k_4 A_4 e^{ik_4 c} = -ic_4 A_0 k_4 e^{-ik_4 x}.$$

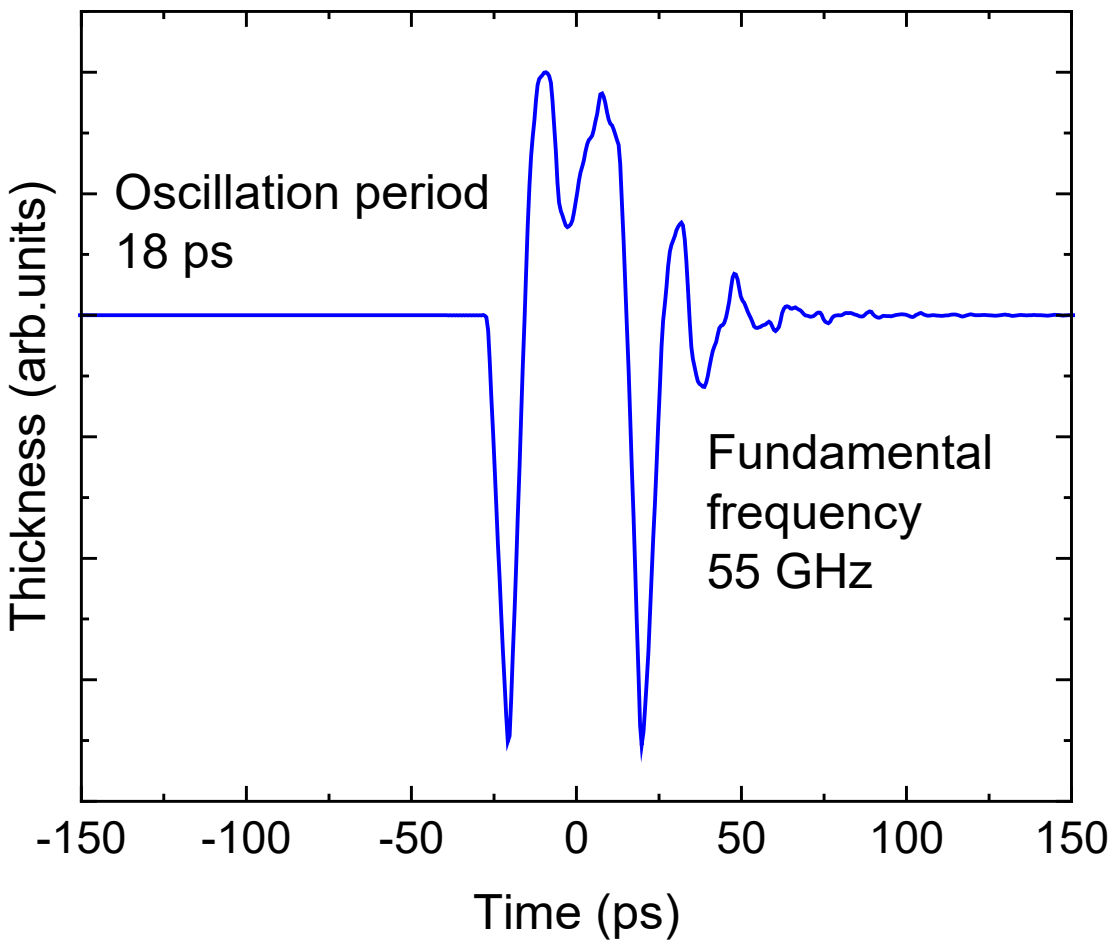

**Figure S3.** Temporal dependence of the thickness of the $Mn_3Sn$ layer accounting for the internal technological layers.

Fig. S3 shows the result of solving the equations above and performing the inverse Fourier transform of the temporal evolution of the Mn3Sn layer thickness. Because of the impedance mismatch, the technological layers introduce additional decaying acoustic oscillations (echoes) inside the $Mn_3Sn$ layer. Note that the characteristic frequency of these oscillations, 55 GHz, differs from the one of 110 GHz observed in the experiment. For this reason, the origin of the measured oscillations remains an open question.

## S3. Criticality of parameters for picosecond-scale features

Fig. S4 demonstrates how the picosecond pulse shaping (PPS) effect depends on the photoelastic parameters and the dielectric function of the $Mn_3Sn$ layer. The necessary condition for having polarization changes is the anisotropy of either of these parameters. In the system under study, there are two photoelastic constants ($p_x, p_y$) and two refractive index components ($n_x$, $n_y$). Each of these four parameters has real and imaginary parts. We limit ourselves to three cases demonstrated in Fig. S4, panels a, b, and c:

(a) Isotropic dielectric function $\epsilon_0$ ($n_x = n_y$); the same values for moduli of photoelastic constants ($p_x = p_y$); varying the argument of $\varphi_x = \varphi_y$.

(b) Isotropic dielectric function $\epsilon_0$ ($n_x = n_y$); the same non-equal values for arguments $\varphi_x$ and $\varphi_y$ and varying the modulus of $p_x$

(c) Marginally anisotropic $\epsilon_0$ with fixed photoelastic parameters $p_x$ and $p_y$.

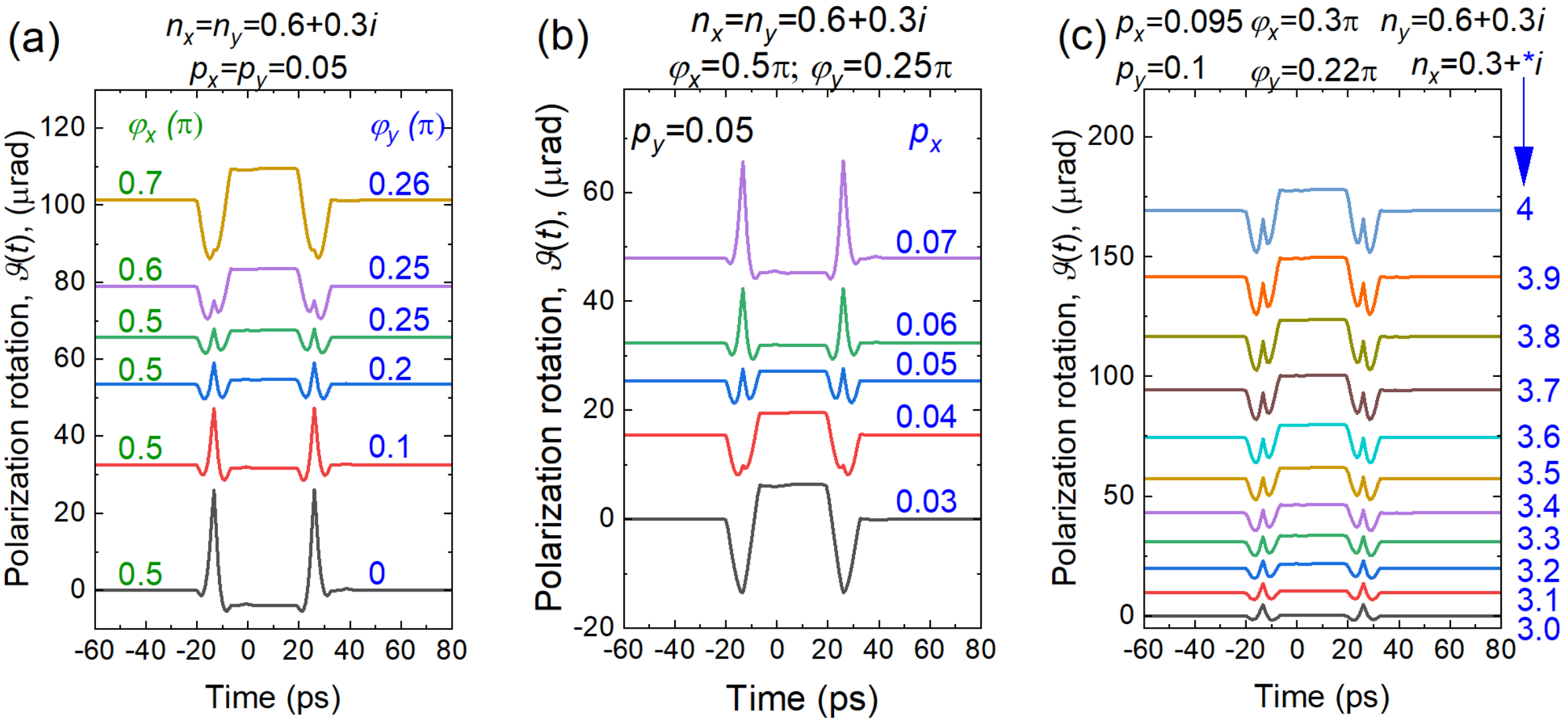

**Figure S4.** Sensitivity of the polarization rotation signal to the anisotropic photoelastic and optical properties of the $Mn_3Sn$ layer.

# S4. Detection of polarization rotation and ellipticity modulation

## *S4.1. Detailed setup description*

The orientation of coordinate axes, observation direction, polarity of the detector, and definitions of $\theta_1$ $\theta_2$, and $\theta_3$, read from the scales at the waveplates’ holders shown in Fig. S5, are all important for relating the balance detector readings with the experimental measurables.

In our pump-probe experiment, the probe beam is initially linearly polarized along the vertical y-axis. After reflection from a non-polarizing beamsplitter, the beam propagates along the optical axis toward the sample. The polarization state of the probe prior to the sample is controlled by a half-wave plate ($HWP_1$). The fast axis of $HWP_1$ is oriented at an angle $\theta_1$ measured counterclockwise (CCW) from the y-axis. This element remains in the optical path for all measurement configurations.

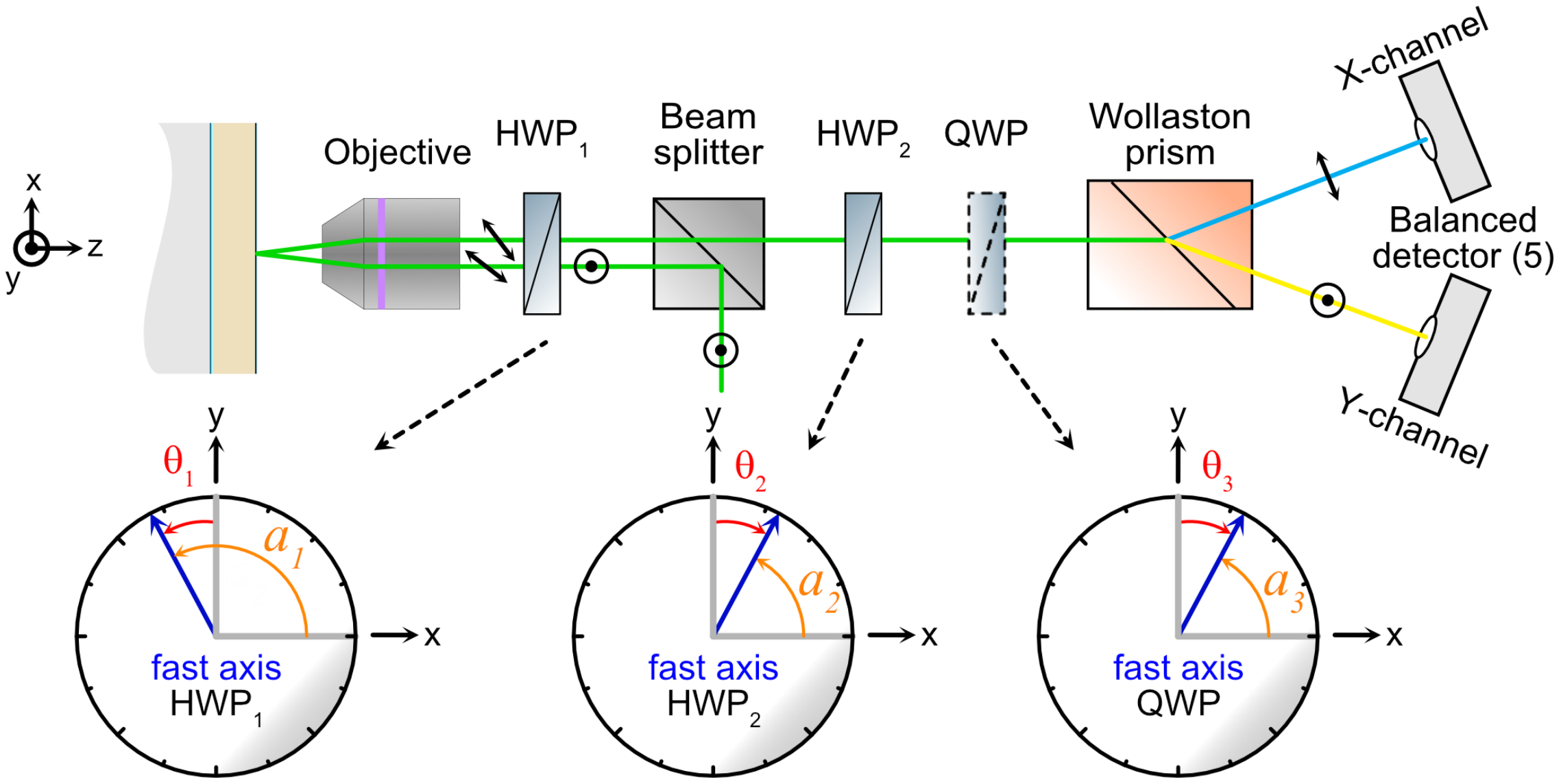

**Figure S5.** Definition of the orientations of the waveplates’ fast axes.

Upon reflection from the sample, the probe beam acquires small strain-induced changes in polarization rotation and ellipticity. The reflected beam retraces its path through $HWP_1$ and the beamsplitter, then is directed to the detection channel.

Depending on the measurement configuration, the detection channel includes either a second half-wave plate ($HWP_2$) or a combination of $HWP_2$ and a quarter-wave plate (QWP). The fast axis of $HWP_2$ is oriented at an angle $\theta_2$ measured clockwise (CW) from the y-axis, while the fast axis of QWP is oriented at an angle $\theta_3$, also measured CW from the y-axis.

After passing through the retarders, the beam enters a Wollaston prism, which separates the field into a horizontally polarized (x) component directed to the positive detector channel and a vertically polarized (y) component directed to the negative detector channel. The balanced photodetector output is

$$V(t) \propto P_X(t) - P_Y(t),$$

where $P_X$ and $P_Y$ are the optical powers in the two channels.

In each configuration, we first perform a DC calibration without pump excitation. The $HWP_2$ (and QWP) are adjusted such that all light is directed into the positive channel (maximum-intensity configuration). The corresponding DC signal is denoted $V_{\mathrm{DC}}$.

During pump–probe scans, a high-pass filter removes the DC contribution, so only the strain-induced AC modulation of $V(t)$ is recorded.

Throughout this work, *polarization rotation* is defined as a CCW rotation of the polarization ellipse with respect to the initial polarization direction. The *ellipticity* is defined through the Stokes parameter $S_3$ using the decreasing-phase convention described below.

### *S4.2. General parametrization and sign conventions*

We adopt the *decreasing-phase* convention,

$$\boldsymbol{E}(t) = \Re\left[\boldsymbol{E}\, e^{-i\omega t}\right],$$

and assume propagation of the *reflected* beam along the $+\mathrm{z}$ direction. Importantly, the detector views the beam along the *opposite direction*, i.e., along -z.

In terms of the complex field amplitudes $\boldsymbol{E} = (E_x, E_y)^{\mathrm{T}}$, the Stokes parameters read:

$$\boxed{\begin{aligned} S_0 &= |E_x|^2 + |E_y|^2, \\ S_1 &= |E_x|^2 - |E_y|^2, \\ S_2 &= 2\,\Re\{E_x E_y^*\}, \\ S_3 &= -2\,\Im\{E_x E_y^*\}. \end{aligned}}$$

With this convention:

$$\begin{aligned} \text{left-hand circular (LHC) polarization (viewed along +z): } & S_3 > 0, \\ \text{right-hand circular (RHC) polarization (viewed along +z): } & S_3 < 0. \end{aligned}$$

Since the detector views the beam along -z, the apparent rotation reverses:

$$\boxed{\begin{aligned} S_3 > 0 \text{ (LHC)} &\Rightarrow \text{CW rotation as seen by the detector,} \\ S_3 < 0 \text{ (RHC)} &\Rightarrow \text{CCW rotation as seen by the detector.} \end{aligned}}$$

Immediately before the detection optics, the reflected probe beam is nearly vertically polarized. Small strain-induced perturbations are described by a rotation angle $\vartheta(t)$ and an ellipticity parameter $\psi(t)$. A positive rotation $\vartheta > 0$ corresponds to a CCW tilt of the polarization ellipse away from that of the incident beam polarization.

The Jones parametrization then reads:

$$\boldsymbol{E}_{\mathrm{in}}(t) = E_0 \begin{pmatrix} -\vartheta(t) + i\,\psi(t) \\ 1 \end{pmatrix} + \mathcal{O}(\vartheta^2, \psi^2),$$

where the real part of the x-component encodes rotation $\vartheta$, and the imaginary part encodes ellipticity $\psi$.

Inserting this into $(1)$ yields

$$\begin{aligned}
S_0 &= I_0 + \mathcal{O}(\vartheta^2, \psi^2), \\
S_1 &= -I_0 + \mathcal{O}(\vartheta^2, \psi^2), \\
S_2 &= -2I_0\,\vartheta(t) + \mathcal{O}(\vartheta^2, \psi^2), \\
S_3 &= -2I_0\,\epsilon(t) + \mathcal{O}(\vartheta^2, \psi^2).
\end{aligned}$$

Thus, the local ellipticity parameter is related to $S_3$ by

$$\boxed{\psi(t) \approx -\frac{S_3(t)}{2I_0}.}$$

Combined with the viewing-direction reversal, one finds :$\psi > 0 \Rightarrow S_3 < 0$, (RHC viewed along +z), CCW ellipticity as seen by the detector (viewing along -z). Similarly, $S_3 > 0$ (LHC), CW rotation as seen by the detector.

The perturbations $(\vartheta, \psi)$ will now be mapped via the Jones matrices of $\mathrm{HWP}_2$ and QWP onto the measurable Stokes parameter $S_1^{(\mathrm{out})}$, which is proportional to the detector output $V(t)$.

### *S4.3. Configuration #0: Reflectivity modulation*

In this configuration, only $\mathrm{HWP}_2$ is used. Its angle is set to $\theta_2 \simeq \frac{\pi}{4}$ so that, in the absence of pump excitation, all optical power is directed into the positive detector channel:

$$P_X^{(\mathrm{DC})} = I_0, \qquad P_Y^{(\mathrm{DC})} = 0,$$

yielding $V_{\mathrm{DC}} \propto I_0$.

A small change in the reflectivity modifies the total intensity:

$$I(t) = I_0[1 + \delta R(t)].$$

In this maximum-intensity configuration, the derivatives of $V_0$ with respect to $\vartheta$ and $\psi$ vanish at linear order; thus, polarization changes contribute only at order $\vartheta^2$ and $\psi^2$. To first order,

$$V_0(t) \propto I_0[1 + \delta R(t)].$$

Since the DC reference satisfies $V_{\mathrm{DC}} \propto I_0$, we obtain a linear order

$$\boxed{\frac{\Delta R(t)}{R} \simeq \frac{V_0(t)}{V_{\mathrm{DC}}}}.$$

Thus, configuration #0 selectively measures the reflectivity modulation. Note that in the experiment, the noise of intensity signals normally appears approximately an order of magnitude larger than that of polarization rotation and ellipticity modulation signals. This happens because the latter geometries involve a balanced configuration that strongly suppresses the noise. This is the main reason we focus on the polarization-rotation and ellipticity-modulation measurements described below.

### *S4.4. Configuration #1: Polarization rotation (Jones analysis)*

In this configuration, we use only $\mathrm{HWP}_2$ in the detection channel. For the Jones analysis, it is convenient to parameterize the retarder angle by $\alpha_2$, defined as the angle of the fast axis of $\mathrm{HWP}_2$ measured counterclockwise from the horizontal x-axis (see Fig. S5). The experimental angle $\theta_2$ (measured clockwise from the vertical y-axis) is related to $\alpha_2$ by $\alpha_2 = \frac{\pi}{2} - \theta_2$.

For the balanced configuration used in the experiment, we have $\theta_2 \simeq \pi/8$ (i.e. $22.5^\circ$), which corresponds to $\alpha_2 = \frac{3\pi}{8}$. The input Jones vector immediately before $\mathrm{HWP}_2$ is written as

$$\boldsymbol{E}_{\mathrm{in}}(t) = E_0 \begin{pmatrix} -\vartheta(t) + i\,\psi(t) \\ 1 \end{pmatrix},$$

where $\vartheta(t)$ is the small CCW rotation of the polarization from the vertical and $\psi(t)$ is the ellipticity parameter, both defined in the decreasing-phase convention. For small perturbations, the total reflected intensity is $\mathrm{I}_0 = |\mathrm{E}_0|^2 + \mathrm{O}(\vartheta^2, \psi^2)$.

A half-wave plate with the fast axis at an angle $\alpha_2$ is described, up to an overall phase, by the Jones matrix

$$J_{\mathrm{HWP}}(\alpha_2) = \begin{pmatrix} \cos 2\alpha_2 & \sin 2\alpha_2 \\ \sin 2\alpha_2 & -\cos 2\alpha_2 \end{pmatrix}.$$

The output field after $\mathrm{HWP}_2$ is therefore

$$\boldsymbol{E}_{\mathrm{out}}(t) = J_{\mathrm{HWP}}(\alpha_2)\,\boldsymbol{E}_{\mathrm{in}}(t) = E_0 \begin{pmatrix} (-\vartheta + i\,\epsilon)\cos 2\alpha_2 + \sin 2\alpha_2 \\ (-\vartheta + i\,\epsilon)\sin 2\alpha_2 - \cos 2\alpha_2 \end{pmatrix}.$$

We denote the components by $E_x(t)$ and $E_y(t)$, respectively. The Stokes parameter $S_1$ after the $\mathrm{HWP}_2$ to first order in $\vartheta$ and $\psi$ is given by

$$S_1^{(\text{out})}(t) = I_0[\sin^2(2\alpha_2) - \cos^2(2\alpha_2)] - 2I_0\,\varphi(t)\sin4\alpha_2 + \mathcal{O}(\vartheta^2, \psi^2).$$

The balanced configuration corresponds to

$$S_1^{(0)} = S_1^{(\text{out})}|_{\varphi=\epsilon=0} = 0 \quad \Rightarrow \quad \sin^2(2\alpha_2) = \cos^2(2\alpha_2),$$

which is satisfied by

$$2\alpha_2 = \frac{\pi}{4} + m\frac{\pi}{2}, \qquad \alpha_2 = \frac{\pi}{8} + m\frac{\pi}{4},$$

with integer $m$. Our experimental choice $\alpha_2 = 3\pi/8$ corresponds to $n = 1$. For this angle, one has $\sin4\alpha_2 = \sin(3\pi/2) = -1$, and therefore

$$S_1^{(0)} = 0, \qquad S_1^{(\text{out})}(t) \approx 2I_0\,\vartheta(t).$$

Importantly, to first order, ellipticity $\epsilon(t)$ does not contribute to this quantity.

The balanced-detector output $V_1(t)$ is proportional to the difference of the photocurrents in the two channels, i.e., to $S_1^{(\text{out})}(t)$ up to a gain factor and an overall sign determined by the detector wiring. Using the reference $V_{\text{DC}} \propto I_0$ from Configuration #0 and choosing the sign convention such that a positive $V_1$ corresponds to an excess of power in the horizontal channel for the unpumped state, we obtain

$$\boxed{\vartheta(t) \simeq -\frac{1}{2}\frac{V_1(t)}{V_{\text{DC}}}}.$$

### *S4.5. Configuration #2: Ellipticity modulation*

In Configuration #3, the detection channel contains both the $\text{HWP}_2$ and the QWP. As in the previous subsection, we denote by $\alpha_2$ the effective angle of the fast axis of $\text{HWP}_2$ measured CCW from the x-direction, and by $\alpha_3$ the corresponding angle for QWP (see Fig. S5). The experimental settings $\theta_2$ and $\theta_3$ (measured CW from the y-direction) are chosen such that

$$\alpha_2 = \frac{3\pi}{8}, \qquad \alpha_3 = \frac{\pi}{4},$$

which ensures both a balanced DC state and selective sensitivity to ellipticity. The input field before $\text{HWP}_2$ is again given by

$$\boldsymbol{E}_{\text{in}}(t) = E_0\begin{pmatrix} -\vartheta(t) + i\,\psi(t) \\ 1 \end{pmatrix}.$$

The half-wave plate and quarter-wave plate are described, up to overall phases, by the Jones matrices

$$J_{\mathrm{HWP}}(\alpha_2) = \begin{pmatrix} \cos 2\alpha_2 & \sin 2\alpha_2 \\ \sin 2\alpha_2 & -\cos 2\alpha_2 \end{pmatrix},$$

$$J_{\mathrm{QWP}}(\alpha_3) = \begin{pmatrix} \cos^2\alpha_3 + i\sin^2\alpha_3 & (1-i)\cos\alpha_3\sin\alpha_3 \\ (1-i)\cos\alpha_3\sin\alpha_3 & \sin^2\alpha_3 + i\cos^2\alpha_3 \end{pmatrix}.$$

The total Jones operator of the detection retarders is

$$J_{\mathrm{det}} = J_{\mathrm{QWP}}(\alpha_3)\, J_{\mathrm{HWP}}(\alpha_2),$$

so that the field immediately before the Wollaston prism is

$$\boldsymbol{E}_{\mathrm{out}}(t) = J_{\mathrm{det}}\, \boldsymbol{E}_{\mathrm{in}}(t) = \begin{pmatrix} E_x(t) \\ E_y(t) \end{pmatrix}.$$

For the experimentally relevant choice $\alpha_2 = 3\pi/8$ and $\alpha_3 = \pi/4$, a straightforward calculation yields, to first order in $\vartheta$ and $\psi$,

$$E_x(t) = \frac{\sqrt{2}\, E_0}{2} [1 + \psi(t) + i\, \vartheta(t)] + \mathcal{O}(\vartheta^2, \psi^2),$$

$$E_y(t) = \frac{\sqrt{2}\, E_0}{2} [1 - \psi(t) - i\, \vartheta(t)] + \mathcal{O}(\vartheta^2, \psi^2).$$

The corresponding Stokes parameter $S_1$ is

$$S_1^{(\mathrm{out})}(t) = |E_x(t)|^2 - |E_y(t)|^2.$$

Using the expansions above,

$$|E_x(t)|^2 \approx \frac{I_0}{2} [1 + 2\psi(t)]$$

$$|E_y(t)|^2 \approx \frac{I_0}{2} [1 - 2\psi(t)]$$

so that, to linear order,

$$S_1^{(0)} = 0, \qquad S_1^{(\mathrm{out})}(t) \approx 2I_0\, \epsilon(t),$$

with no first-order contribution from the polarization rotation $\vartheta(t)$ or from the reflectivity modulation. The balanced-detector output is thus proportional, up to an overall sign, to the Stokes parameter $S_1^{(\mathrm{out})}(t)$. Using the same sign convention as in Configuration #1 and $V_{\mathrm{DC}} \propto I_0$ from Configuration #0 as the intensity reference, we write

$$\boxed{\psi(t) \simeq -\frac{1}{2} \frac{V_2(t)}{V_{\mathrm{DC}}}}.$$

In this Configuration #2, the chosen orientations of $HWP_2$ and QWP ensure that the balanced signal $V_2(t)$ is linearly sensitive only to the ellipticity parameter $\psi(t)$, while the contributions from polarization rotation and reflectivity enter only at second order.

## S5. Temperature dependence of the photoelastic response of 30-nm Mn3Sn film

Figure S6 presents the temperature dependence of the polarization rotation and ellipticity signals measured from a 30-nm-thick $Mn_3Sn$ film. The overall temporal profiles of both signals remain qualitatively similar over the investigated temperature range of 5–150 K. In particular, the characteristic picosecond-scale features persist up to 150 K, although their amplitudes and temporal shapes exhibit some temperature-dependent variations. The observed temperature-dependent shift of the signals is attributed to changes in the acoustic propagation time through the MgO substrate associated with the temperature dependence of the sound velocity.

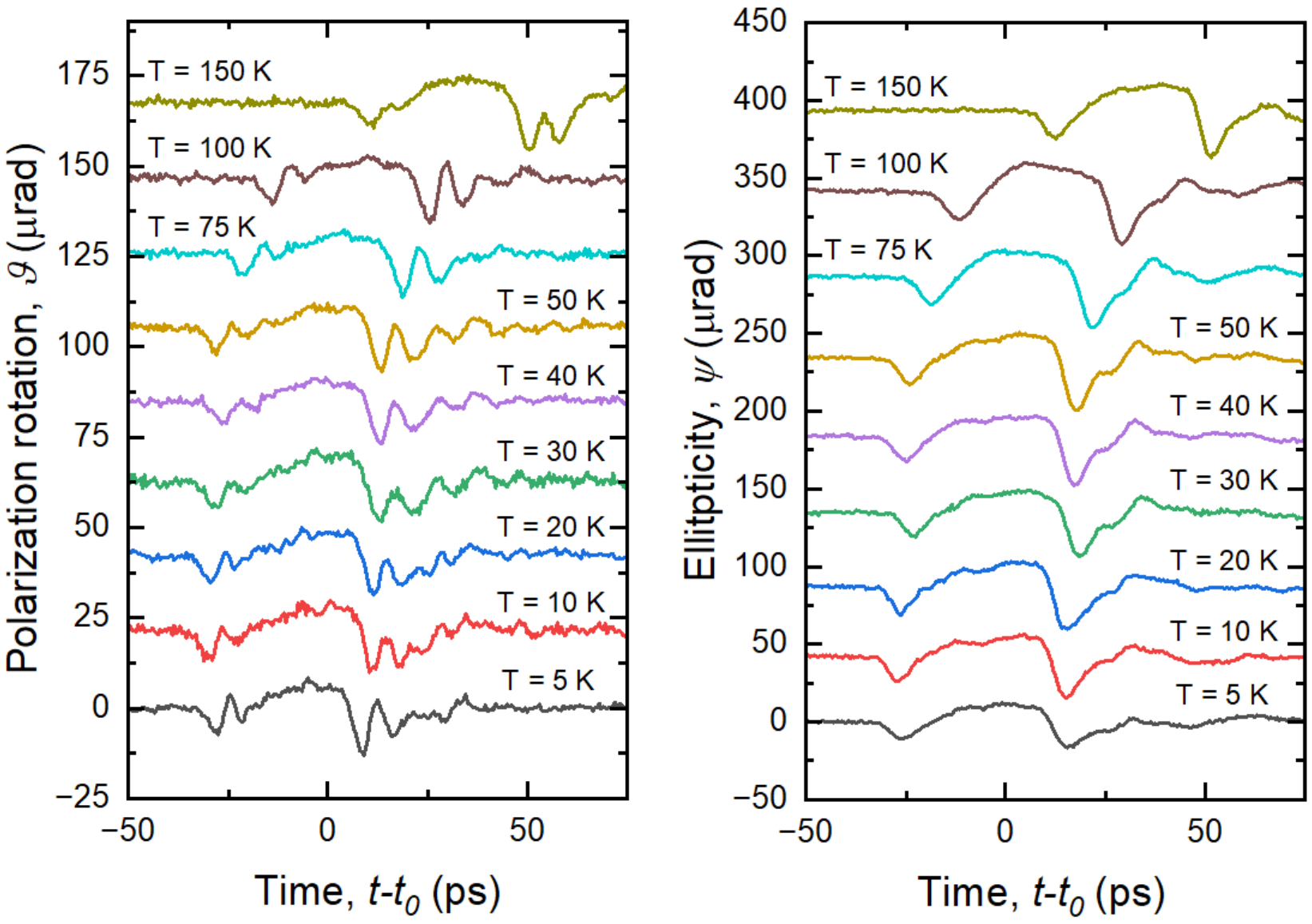

**Figure S6.** Temperture dependencies of polarization rotation and ellipticity signals measured from 30-nm thick Mn3Sn film sample.

## S6. Reflectivity modulation versus polarization rotation signals

Figure S7 compares the reflectivity modulation and polarization rotation signals. The latter, measured using balanced detection, exhibits a noise level more than an order of magnitude lower, also resulting in an improvement in the signal-to-noise ratio. Furthermore, our numerical simulations (Figure S7b,d) predict pronounced picosecond-scale features in the polarization rotation signal, whereas no comparable features are expected in the reflectivity modulation. This difference is consistent with the experimental observations (Figure S7a,c).

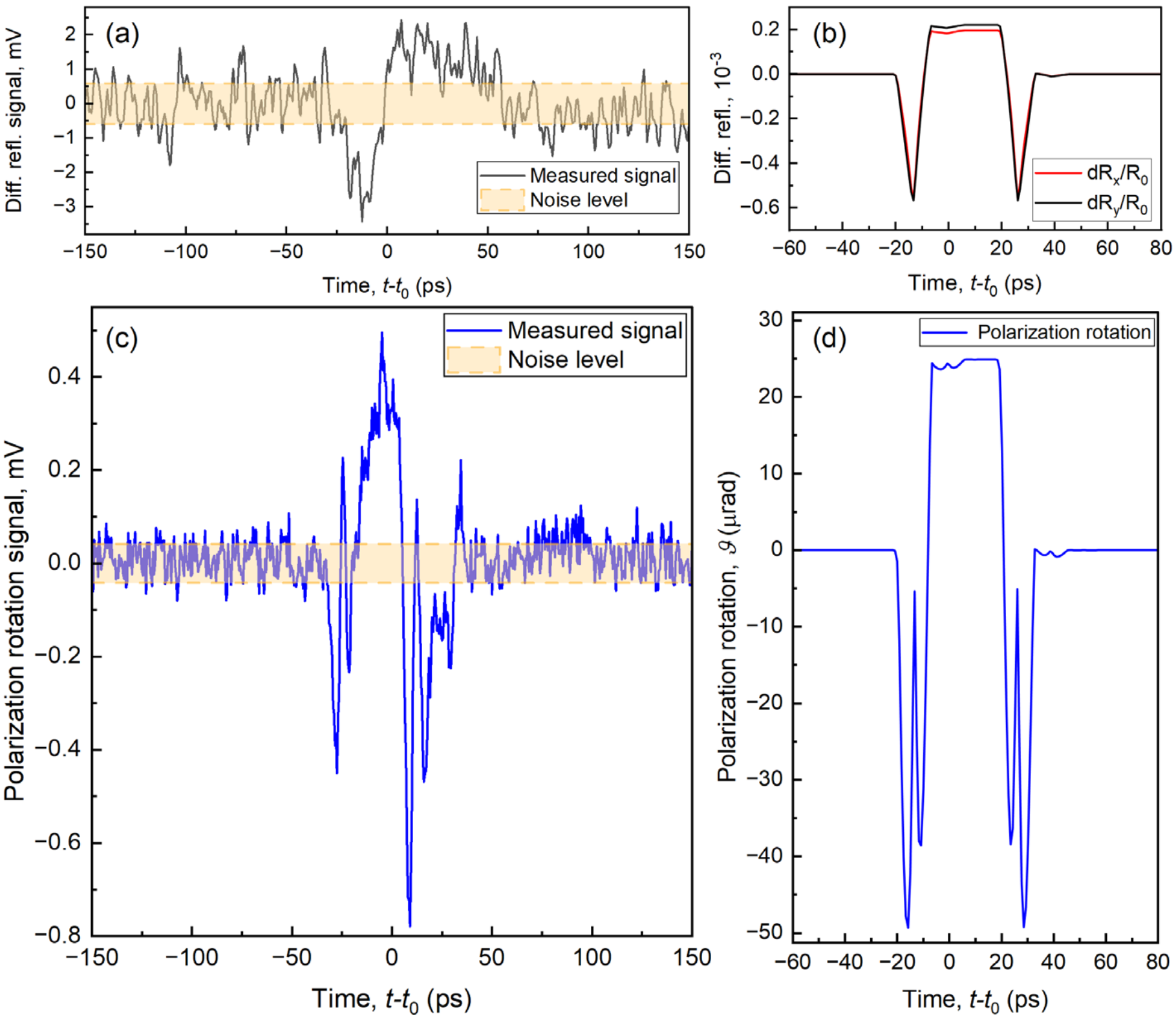

**Figure S7.** Comparison of experimentally measured (a,c) and simulated (b,d) reflectivity modulation (a,b) and polarization rotation (c,d) signals. The shaded yellow regions in (a) and (c) indicate the ±1 standard deviation of the background noise.

These results justify our focus on polarization-resolved measurements using balanced detection in the present study.

## S7. Dependence of the photoelastic response on probe fluence

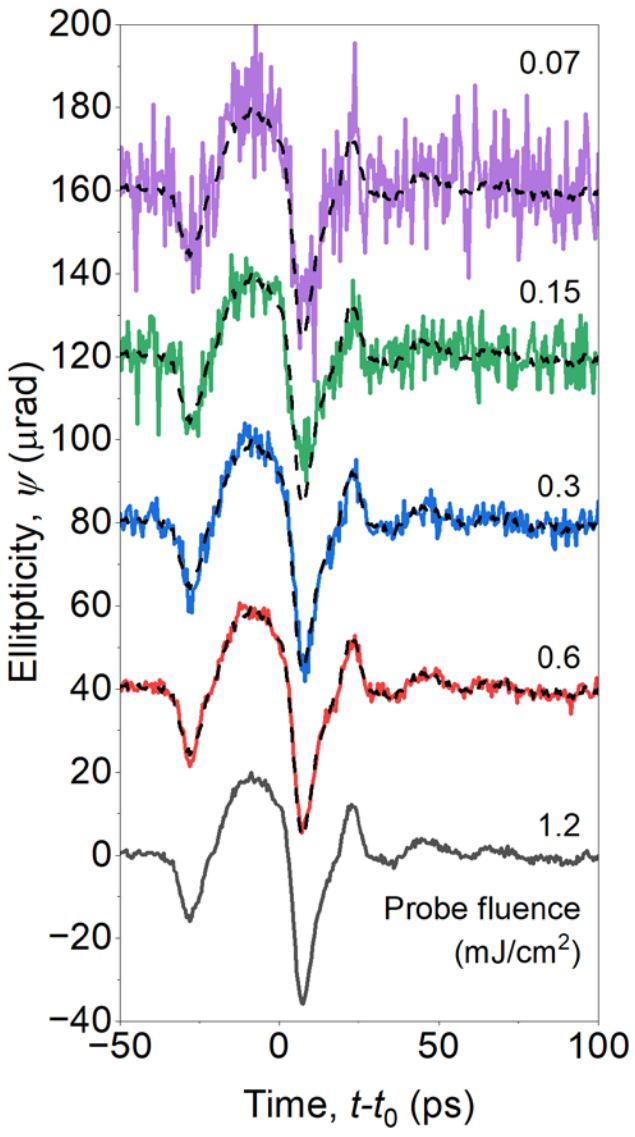

**Figure S8.** Ellipticity signals measured from a 30-nm-thick $Mn_3Sn$ film at different probe fluences, ranging from 0.07 to 1.2 mJ/$cm^2$. The signals are vertically offset for clarity. The dashed black curves reproduce the signal measured at the highest probe fluence (1.2 mJ/$cm^2$), shifted vertically for comparison.

Figure S8 compares the ellipticity signals measured at different probe fluences. Despite the substantial variation in the signal-to-noise ratio, the temporal profiles remain essentially unchanged over the entire investigated range. This demonstrates that probe-induced perturbations do not significantly affect the observed temporal dynamics.

Direct optical excitation of $Mn_3Sn$ by the pump beam is additionally suppressed by the 50-nm-thick Ti transducer and beam divergence during propagation through the 170-μm-thick MgO substrate. Taking into account the pump spot diameter of 2.25 μm at the Ti film, Gaussian beam propagation, and the estimated optical transmission of a 50-nm Ti layer, we obtain a pump fluence reaching $Mn_3Sn$ of approximately 0.01 $mJ/cm^2$. This value is substantially below the probe fluence used in the measurements.

These results indicate that direct optical excitation and probe-induced perturbations have no significant influence on the measured picosecond-scale photoelastic response.

## S8. The role of additional nanometer layers

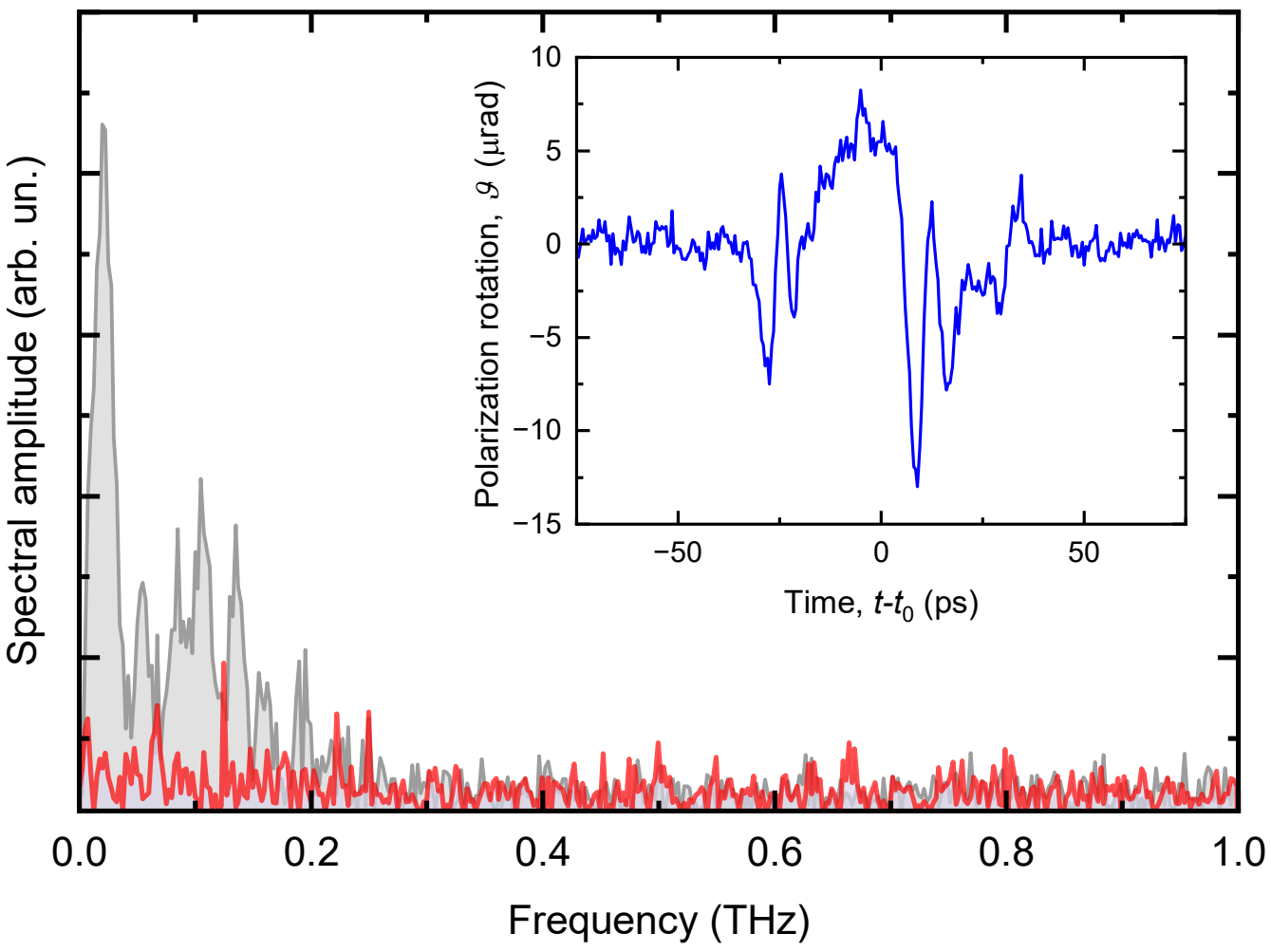

**Figure S9.** Fourier amplitude spectrum of the experimentally measured polarization rotation signal shown in the inset (gray line). The red line represents the noise spectrum calculated from a time interval of equal duration outside the acoustic response.

Figure S9 presents the Fourier amplitude spectrum of the measured polarization rotation signal. The spectral components associated with the photoelastic response are predominantly confined to frequencies below approximately $f_e =$0.3 THz, whereas at higher frequencies the spectrum approaches the noise background. The characteristic frequency at which the finite thickness of an additional layer becomes relevant can be estimated as $f_e \sim {}^{s}/_{2d_e}$, where $s$ is the longitudinal sound velocity and $d_e$ is the layer thickness. For the nanometer-scale capping layers and the measured surface roughness of approximately 1.6 nm, the corresponding characteristic frequencies are of the order of 1 THz or higher. Therefore, within the experimentally relevant frequency range, the additional layers and surface roughness are not expected to significantly modify the temporal profile of the reflected acoustic pulse. This supports neglecting their influence in the simplified acoustic model used in the present work.

## S9. Estimation of the uncertainty in the extracted optical constants

The complex refractive indices of $Mn_3Sn$ at the probe wavelength of 525 nm were estimated from the experimentally measured optical reflectance and transmittance of $Mn_3Sn$ films with nominal thicknesses of 20 and 30 nm. The measurements were performed at 5 K for two orthogonal linear polarizations of the incident light, corresponding to the (x) and (y) crystallographic directions.

The reflectance was determined relative to a silicon reference with a reflectance of 0.370 [D. Franta, et al., Appl. Surf. Sci. 421, 405 (2017)], while the transmittance was normalized to the incident intensity measured without the sample. For each film thickness and polarization, measurements were performed at four different positions on the sample. The resulting mean values and relative standard deviations are summarized in Table S1.

| Thickness (nm) | Polarization | Reflectance, measured | Reflectance, Extracted | Transmittance, measured | Transmittance Optimized |
| --- | --- | --- | --- | --- | --- |
| 20 | (x) | 0.549 ± 6% | 0.599 | 0.148 ± 1% | 0.140 |
| | (y) | 0.577 ± 10% | 0.612 | 0.141 ± 8% | 0.133 |
| 30 | (x) | 0.678 ± 5% | 0.668 | 0.072 ± 2% | 0.074 |
| | (y) | 0.694 ± 5% | 0.683 | 0.068 ± 2% | 0.069 |

**Table S1.** Experimentally measured and numerically optimized reflectance and transmittance of $Mn_3Sn$ films at 525 nm and 5 K. The uncertainties represent the relative standard deviations of measurements at four different sample positions.

The optical transmittance and reflectance were simulated using the transfer-matrix method (TMM), taking into account the multilayer structure of the samples. For each polarization, the complex refractive index of $Mn_3Sn$, $n_i \sim Re\{n_i\} + Im\{n_i\}i,$, was assumed to be identical for the 20- and 30-nm films and was determined by simultaneously minimizing the deviations between the calculated and measured reflectance and transmittance.

For each film thickness (d), the relative deviation was defined as

$$D_d(n) = \sqrt{\left(\frac{R_d^{TMM}(n)-R_d^{exp}}{R_d^{exp}}\right)^2 + \left(\frac{T_d^{TMM}(n)-T_d^{exp}}{T_d^{exp}}\right)^2}.$$

The total deviation was calculated as

$$D(n) = \sqrt{D_{20}^2(n) + D_{30}^2(n)}.$$

The minimization yielded the complex refractive indices:

$$n_x = 0.6 + 3.0i,$$

$$n_y = 0.6 + 3.1i,$$

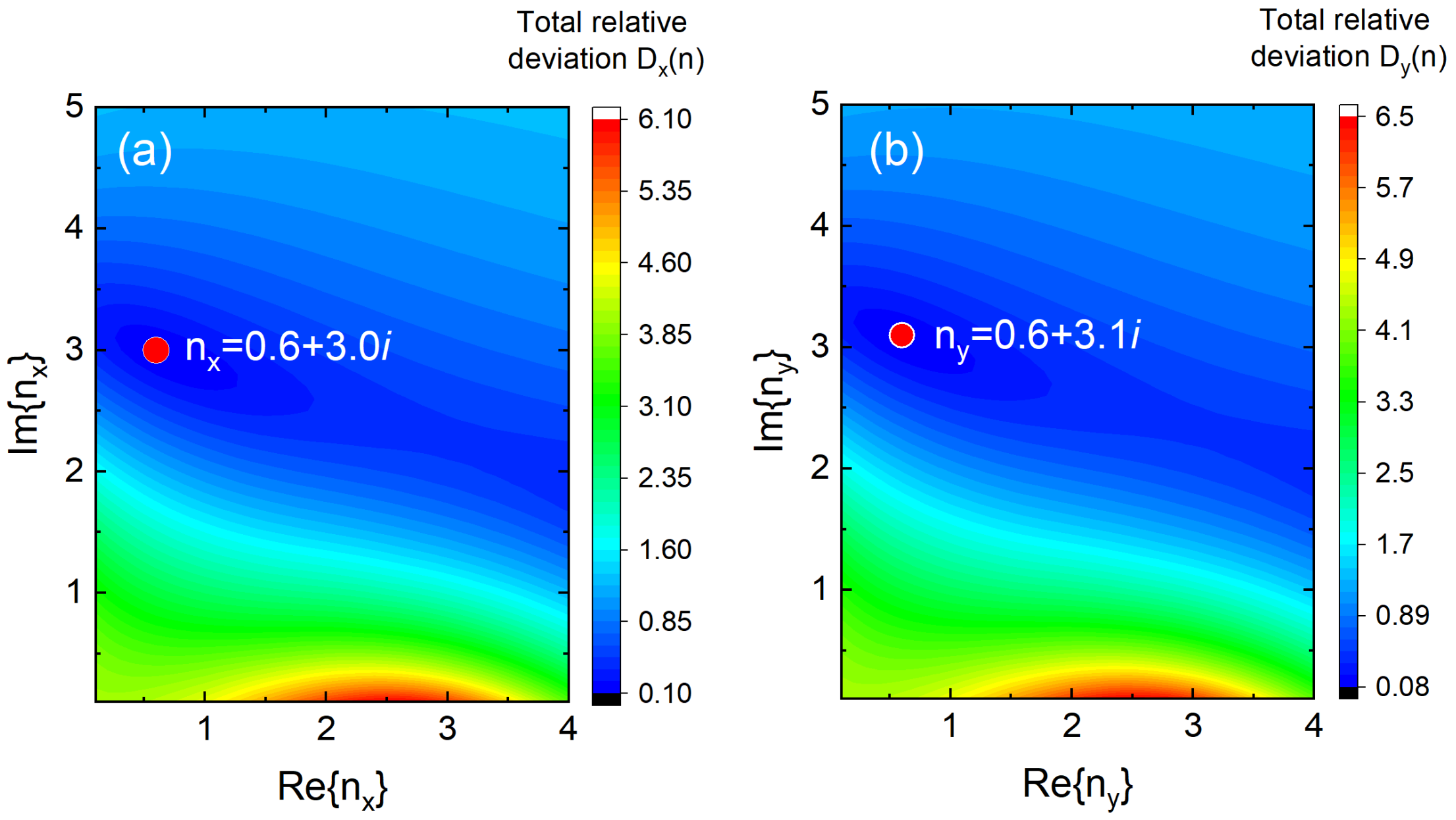

**Figure S10.** Sensitivity of the extracted complex refractive indices to variations in the optical response. Maps of the total relative deviation (a) $D_x(n)$ for x-polarized and (b) $D_y(n)$ for y-polarized light at 525 nm. The optimized refractive indices are indicated by red symbols.

with minimum total deviations of ($D_x^{min}(n) = 0.11$) and ($D_y^{min}(n) = 0.83$), respectively. These values indicate a characteristic residual discrepancy between the experimental data and the TMM calculations on the order of 0.1. Accordingly, we adopted a relative variation of 0.1 in the calculated optical response as a conservative tolerance for evaluating the sensitivity of the extracted refractive indices. To assess this sensitivity, we varied the real and imaginary parts of the complex refractive index simultaneously around their optimized values. For each polarization, we identified the region of the $(Re\{n\}, Im\{n\})$ parameter space in which all four calculated optical coefficients, $R_{20}$, $T_{20}$, $R_{30}$, $T_{30}$ deviate by no more than 0.1 from their corresponding values at the optimized refractive index. Within the adopted 0.1 tolerance, the estimated parameter ranges are:

$$0.3 < Re\{n_x\} < 1.0,$$

$$2.8 < Im\{n_x\} < 3.2,$$

$$0.3 < Re\{n_y\} < 1.0,$$

$$2.9 < Im\{n_x\} < 3.3.$$

The analysis reveals a pronounced difference in the sensitivity of the optical response to the real and imaginary parts of the refractive index. In particular, the imaginary part (Im{n}), which governs optical absorption, is better constrained than the real part (Re{n}). The overall uncertainty of the complex refractive index is evaluated by its magnitude $|n|$ within the admissible parameter regions. The resulting estimated ranges are:

$$2.91 < |n_x| < 3.23,$$

$$3.00 < |n_y| < 3.32.$$

The resulting relative widths of approximately 10% estimate the sensitivity of the extracted refractive-index magnitudes to variations in the optical response, rather than a statistical confidence interval. The intervals from this analysis quantify the sensitivity of the calculated optical response to refractive-index variations under the adopted 0.1 tolerance. Additional systematic uncertainties, including the approximately ±0.5 nm uncertainty in film thickness determined by X-ray reflectivity characterization, possible spatial inhomogeneity of the $Mn_3Sn$ films, and uncertainties associated with the optical properties of the constituent layers, are expected to be smaller and are not explicitly included in this analysis.

## S10. Reproducibility and magnetic-field dependence of the photoelastic response

Figure S11 compares the polarization rotation and ellipticity signals measured under different magnetic fields and at different positions on the sample. The characteristic temporal features are reproducible in both cases. However, variations with magnetic field are comparable to those from measurements at different sample positions.

In our experimental geometry, changing the magnetic field introduces small mechanical displacements that require realignment of the tightly focused pump and probe beams. Consequently, measurements at different magnetic fields cannot be performed under strictly identical excitation and detection conditions. We therefore conclude that no systematic magnetic-field dependence of the polarization rotation or ellipticity signals can be resolved within the experimental reproducibility of our measurements.

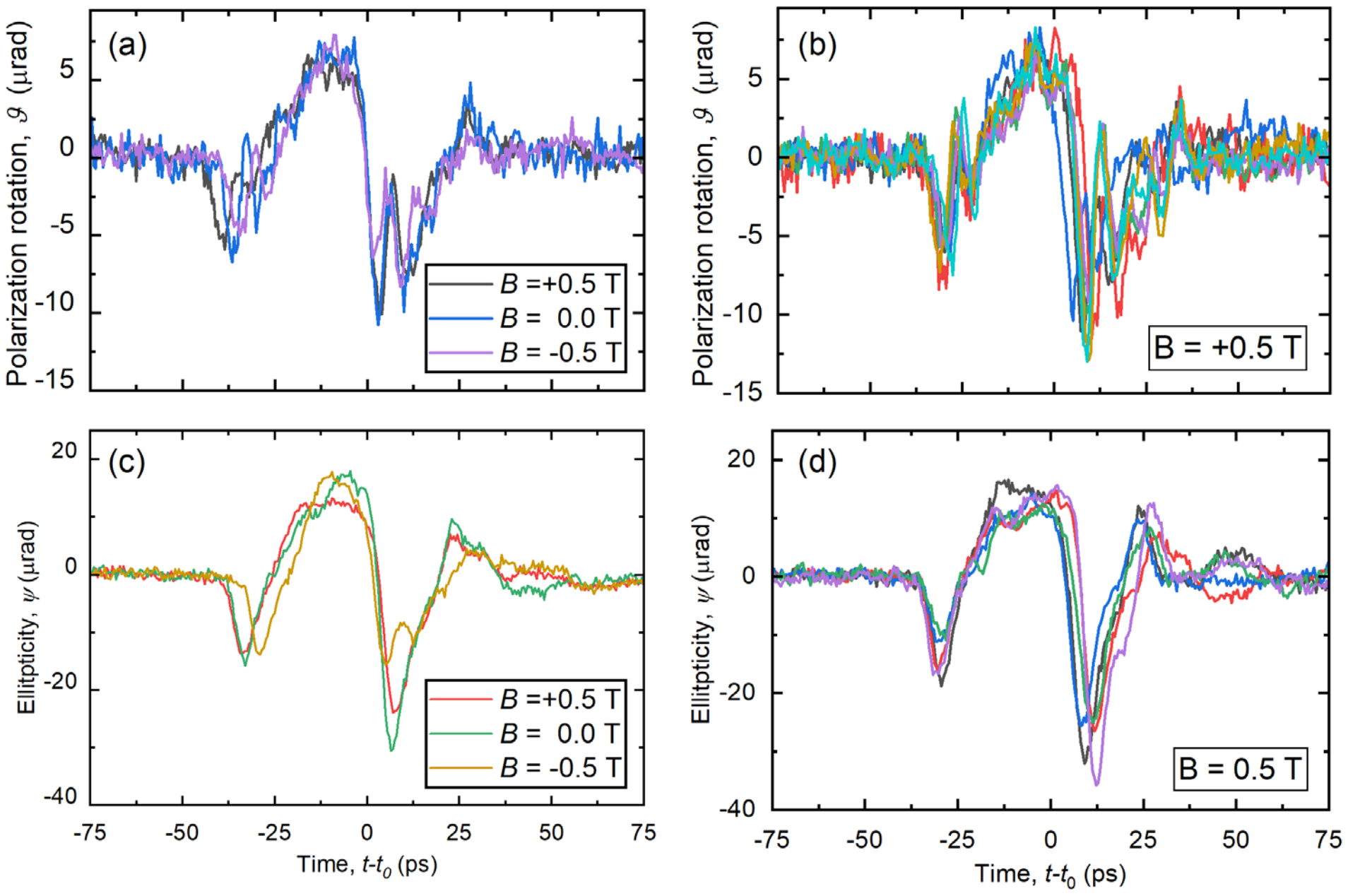

**Figure S11.** Polarization rotation (a,b) and ellipticity (c,d) signals induced by coherent THz acoustic phonons in a $Mn_3Sn$ film. Panels (a,c) show measurements performed at different external magnetic fields ($B = -0.5, 0, 0.5\ T$), while panels (b,d) show signals measured at different positions on the sample under the same applied magnetic field. The data are reproduced from Figure 2 of the main manuscript without vertical offsets.